\documentclass[aps,prd,twocolumn,superscriptaddress,nofootinbib]{revtex4-2}

\usepackage{soul}
\usepackage{xcolor}
\usepackage{amsmath}
\usepackage{graphicx}

\defcitealias{fernandez2020}{FFL20}

\newcommand{\orcid}[1]{\href{https://orcid.org/#1}{\includegraphics[width=9pt]{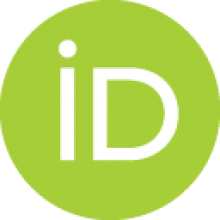}}}

\begin{document}

%%%%%%%%%%%%%%%%%%% TITLE PAGE %%%%%%%%%%%%%%%%%%%
\title{Emulating Disk Ejecta from Black Hole - Neutron Star Mergers}

\author{Joseph Bardwell\orcid{0009-0009-4804-1614}}
\email[]{jbardwel@ualberta.ca}
\affiliation{Department of Physics, University of Alberta, Edmonton, AB T6G 2E1, Canada}

\author{Rodrigo Fern\'andez\orcid{0000-0003-4619-339X}}
\email[]{rafernan@ualberta.ca}
\affiliation{Department of Physics, University of Alberta, Edmonton, AB T6G 2E1, Canada}

\date{\today}

\begin{abstract}
The accretion disk that forms in neutron star (NS) mergers is a major source of ejecta for the kilonova transient. Disk outflow production is complex, however, involving multiple physical processes and requiring numerical simulation for long timescales. Here we develop a machine learning emulation approach for disk ejecta, designed for rapid parameter inference from future multimessenger observations. As a first step, we focus on black hole (BH)-NS mergers, and train emulators using two sets of new axisymmetric, long-duration viscous hydrodynamic simulations of disks around BH remnants. The first set consists of $30$ simulations in terms of 3 input parameters, and the second set has $70$ additional simulations for 7 input parameters, in each case covering the plausible range for NS tidal disruption. These two training sets comprise the densest sampling of BH-NS merger disk parameter space to date. The neural network  emulator trained on the combined dataset predicts key scalar output quantities (ejected disk fraction, average velocity, average composition) with mean out-of-fold interpolation errors of $3-8\%$, excluding potentially larger systematic uncertainties. 
It also sharply reduces computational costs: a single function evaluation 
requires less than 70 core-$\mu$s, compared to an average of 1.5 core-years for a full simulation. As a first application, we use the emulator to disentangle the relative importance of input parameters and identify the primary drivers of disk outflow properties.
Our results provide a scalable framework for future extensions into higher fidelity modeling of NS merger accretion disks, as well as for the more complex NS-NS merger parameter space.
\end{abstract}

\maketitle

%%%%%%%%%%%%%%%%%%%%%%%%%%%%%%%%%%%%%%%%%%%%%%%%%%%%%%%%%%%%%%%%%%%%%%%
\section{Introduction}

Gravitational wave astronomy has made great progress since the first
observation of a binary black
hole (BH) merger  in 2015 \cite{abbott2016}, with the latest
catalog having nearly 400 sources \cite{ligo_gwtc-5.0}. 
Multi-messenger detections have been very rare 
in comparison,  
with the neutron star (NS) merger GW170817/AT2017gfo being the only success
in more than 
10 years \cite{abbott2017,ligogw170817multi-messenger}. 
Future LIGO-Virgo-Kagra observing runs \cite{LVK_future-runs} and 3rd generation detectors \cite{CE,ET}
are expected to yield larger event rates, increasing the chance of more multi-messenger detections.

Key to our progress 
are multi-messenger parameter inference frameworks 
that aim to constrain the progenitor binary and 
dense matter equation of state (EOS) using the joint gravitational and electromagnetic
signal from NS mergers (e.g., \cite{coughlin2019,breschi_2021b,raaijmakers2021,nicholl_2021,sarin2024,rose2026}). 
Due to the large number of forward model evaluations required, 
these frameworks connect binary parameters and 
ejecta properties using 
semi-analytic fits to numerical relativity simulations for some quantities
\cite{dietrich_2017,radice2018,kruger2020,dietrich_2020,nedora_2022}. 
When it comes to the
accretion disk contribution, the quantities required by kilonova models 
(fraction of the disk ejected, outflow velocity
and composition) are in most cases left as free or fitted 
parameters.  
To our knowledge, only one analytic formula for the fraction of 
the disk ejected exists \cite{raaijmakers2021}, 
covering only a subset of the input parameter space.

Recent work has pointed out biases in inferred parameters 
introduced by the choice of fit to numerical relativity simulations, 
particularly when applied outside the original calibration range \cite{henkel2025,ristic2025}. 
In some cases, employing uniform priors on ejecta parameters 
leads to statistically superior fits that
contradict expectations from semi-analytic formulae, with key quantities 
such as disk outflow velocity railing against their lower prior 
boundaries \cite{rose2026}. For events like AT2017gfo, where the disk outflow 
contribution dominates, the disk ejecta mass is the most constrained and impactful 
parameter for the kilonova \cite{hussenot2025}, yet no broadly applicable physical 
prescription for this component is currently in wide use \cite{ristic2025}. These 
tensions underscore the need for refined physics-based prescriptions for disk outflows 
to be integrated into multimessenger parameter inference frameworks.

Production of the disk outflow involves 
a complex interplay of magnetohydrodynamic stresses,  
neutrino emission/absorption, and nuclear processes, with numerical simulation over thousands of disk orbits required for a full 
characterization of the ejecta.
A state-of-the-art description therefore requires long-duration three-dimensional (3D) 
general relativistic (GR) 
magnetohydrodynamics (MHD) coupled with neutrino transport, a physical equation of state, and initial 
conditions consistent with dynamical merger simulations. 
While calculations with some or all of these ingredients exist, they are limited in number 
and/or duration, given their high computational cost \cite{siegel2018,christie2019,shibata2021,hayashi_2022,fahlman2022,hayashi_2023,kiuchi2023,gottlieb2023,fahlman2023,curtis2023,sprouse2024,kawaguchi2025,jiang2025,gutierrez_2025}.

Early studies of mass ejection from NS merger accretion 
disks over the required timescales  
employed axisymmetric viscous hydrodynamic simulations, with otherwise adequate neutrino and 
microphysics treatment (e.g., \cite{fernandez2013,just2015,fujibayashi_2018,haddadi_2023}).
Such simulations, while missing the effects of large-scale polodial magnetic fields, 
have a much lower computational cost than MHD calculations, 
and provide a reasonable estimate of late-time mass ejection when
the disk reaches the advective state \cite{fernandez2019} and/or when the post-merger
field geometry is primarily toroidal \cite{hayashi_2023}. 
A number of systematic studies have explored the physical dependencies of these outflows 
(e.g., \cite{fujibayashi_2020,just_2022}). In particular, \cite{fernandez2020} (hereafter \citetalias{fernandez2020}) 
carried out 27 BH torus simulations spanning the plausible BH-NS range in BH mass and disk mass, 
with their results forming the basis for the fit in \cite{raaijmakers2021}.
Even with their reduced complexity, however, 
the computational cost of a  single viscous hydrodynamic simulation remains too high
for direct inclusion in parameter inference frameworks.

To overcome this
computational bottleneck and deliver physically-grounded inputs for inference pipelines, we develop 
a machine learning emulation approach based on a 
suite of new viscous
hydrodynamic simulations of NS merger accretion disks. We focus on BH-NS mergers, given the simpler 
parameter space involved: the existence of an accretion disk is constrained by the tidal
disruption of the NS, and there is no uncertainty about the nature of the central remnant. 
We build two training datasets that span the plausible BH-NS disk parameter space: a reduced dataset 
varying 3 key parameters across their full ranges, and a larger dataset varying all 7 parameters 
required to fully specify the problem.
We train two emulators, one
on the smaller dataset, and another on the combined dataset, in each case providing key 
output quantities
used by kilonova models quickly enough for practical use\footnote{The emulators are
publicly available at \cite{emulator_www}.}.

The paper is structured as follows. 
Section~\ref{sec:methods} describes the hydrodynamic simulations used to build the training set, along with the input parameter space covered, and the machine learning emulation architecture. 
Section~\ref{sec:results} presents the results of our hydrodynamic simulations; the training, convergence and validation results of the emulators using 
out-of-fold predictions; the application of our combined dataset emulator to examine the dependence
of disk outflow properties on input parameters; an assessment of the computational cost of and acceleration provided
by the combined dataset emulator; and an exploration of the predictive capability of a hypothetically smaller training set 
of higher-cost, higher-fidelity simulations.
Section~\ref{sec:discussion} summarizes our findings and discusses future directions. Appendix~\ref{AppA} describes calibration tests between the current and previous versions
of the hydrodynamic code, Appendix~\ref{AppB} contains additional emulator validation results, and Appendix~\ref{AppC}
contains our combined training dataset.

%%%%%%%%%%%%%%%%%%%%%%%%%%%%%%%%%%%%%%%%%%%%%%%%%%%%%%%%%%%%%%%%%%%%%%%
\section{Methods \label{sec:methods}}

\subsection{Disk Outflow Simulations \& Training Data \label{sec:training_dataset}}

The disk ejecta is obtained from long-duration, axisymmetric viscous hydrodynamic simulations carried out with {\tt FLASH} \cite{fryxell2000,dubey2009}, using the setup described in \cite{fernandez2013,metzger2014,lippuner2017,fernandez2022}. Simulations include angular momentum transport using a shear viscosity that follows the $\alpha$ prescription of \cite{shakura1973}, neutrino emission and absorption using a 3-species leakage scheme with annular lightbulb absorption, and the EOS of \cite{timmes2000} with protons, neutrons, alpha particles, and a representative heavy nucleus ($^{54}\text{Mn}$) in nuclear statistical equilibrium (NSE). The simulations are Newtonian, with the gravity of the BH described using the pseudo-Newtonian potential for a spinning BH of \cite{artemova1996}, neglecting disk self-gravity. Passive tracer particles record thermodynamic and kinematic quantities in the outflow, and are post-processed with the nuclear reaction network {\tt SkyNet} \cite{lippuner_2017_skynet}, with the settings described in \cite{lippuner2017}. A comparison with a similar disk outflow setup using {\tt ALCAR} \cite{just_alcar,just_2015} shows that both codes yield consistent results when using consistent physics and initial conditions \cite{fernandez2024}. 

Simulations start from an equilibrium torus with constant specific angular momentum, electron fraction $Y_{\rm e,init}$, 
and entropy $s_{\rm ini}$ \cite{papaloizou1984,stone1999,fernandez2013}. The grid is discretized in axisymmetric spherical coordinates $(r,\theta)$ with $576$ cells logarithmically spaced in radius and $112$ cells equispaced in $\cos\theta$. The inner radial boundary is set midway between the BH horizon and innermost stable circular orbit (ISCO), and the outer radius is $31,628$ times larger, covering the full range of polar angles. Boundary conditions are outflow in radius and reflecting in polar angle. Ejecta is measured at an extraction radius $r_{\rm ext}=10^9$\,cm, which is far enough from the initial torus that mostly unbound outflow, and less bound convective fluid, is captured within a reasonable run time. Ejecta is considered unbound when it has positive Bernoulli parameter. Simulations are evolved for $7,000$ orbits at $r=R_{\rm d}$, where $R_{\rm d}$ is the radius of initial torus density maximum.
For example, a $3M_\odot$ BH with a torus density peak radius at $50$\,km has an orbital time of $3.3$\,ms, and a simulation time of $23.1$\,s. 
Previous work (e.g., \citetalias{fernandez2020}) 
has shown that such timescales are required for completion of mass ejection, as measured by the mass left over in the domain (neither accreted to the BH nor ejected beyond $r_{\rm ext}$) being less than $\sim 1\%$ of the initial torus mass.

We generate two simulation datasets that differ in the number of input parameters. In both cases, we cover the plausible parameter range for BH-NS mergers in which there is tidal disruption of the NS and a disk with mass 
$>3\times 10^{-3} M_\odot$ is produced. We follow the approach of \citetalias{fernandez2020} to describe this parameter space, guided by semianalytic fits to dynamical BH-NS merger simulations \cite{foucart_2018,kruger2020,pannarale_2014}. 

For each dataset, we choose parameters using Latin Hypercube Sampling (LHS; \cite{audze1977,mckay1979}, for a review 
see \cite{lin2015}) with 10 samples
per input parameter dimension (dataset size $N = 10d$ for $d$ dimensions). This choice is guided by literature on numerical experiments (e.g., \cite{loeppky2009}), 
allowing for uniform coverage of the multidimensional volume while avoiding the poor 
geometric scaling and redundant parameters of a Cartesian grid, which would leave large gaps under the same computational constraints. 
The LHS design divides the range of each parameter into $N$
equal-width intervals in linear or logarithmic space, 
samples randomly from each bin,
and randomizes parameter combinations, ensuring that any one bin for each parameter is sampled only once. 
To reduce localized clusters from a single stochastic realization, we create $10^4$ 
distinct LHS configurations, then select a set that maximizes space-filling uniformity using 
centered discrepancy \cite{hickernell1998}. 
Additionally, to prevent any machine learning extrapolation, we explicitly set the boundary values by enforcing that the minimum and maximum for each parameter in our combined dataset are the samples of their respective bins. This ensures stable interpolation across all parameter space, including edges. For a few simulations, we make minor adjustments in input parameters whenever the
optimal LHS design leads to infeasible parameter combinations (e.g., the initial condition does not converge), until
a viable simulation setup is found. 

\begin{table}
\caption{List of input parameters and corresponding ranges for the two simulation datasets used to train the emulators. From top to bottom: post-merger BH mass $M_{\rm BH}$, initial disk mass $M_{\rm d}$, viscosity parameter $\alpha$, BH spin $\chi_{\rm BH}$, initial disk electron fraction $Y_{\rm e,ini}$, initial entropy $s_{\rm ini}$, and radius of initial torus density peak $R_{\rm d}$. Dataset 1 contains 30 simulations and varies three parameters independently, while Dataset 2 contains an additional 70 simulations spanning the full seven-dimensional parameter space. The disk radius $R_{\rm d}$ is by default a function of BH mass (Eq.~\ref{eq:R_d}). For Dataset 2, a $20\%$ random variation is allowed. The combination of both datasets is referred to as the Full Dataset.
}
\label{tab:param_ranges}
\begin{ruledtabular}
\begin{tabular}{lcc}
Parameter & Dataset 1 & Dataset 2\\
\hline
$M_{\rm BH}\;(M_\odot)$ & 2.5--15 & 2.5--15\\
$M_{\rm d}\;(M_\odot)$ & 0.01--0.30 & 0.003--0.30\\
$\alpha$ & 0.03--0.10 & 0.03--0.10\\
$\chi_{\rm BH}$ & 0.8 (fixed) & 0.7--0.95\\
$Y_{\rm e,ini}$ & 0.15 (fixed) & 0.10--0.20\\
$s_{\rm ini}\; (\rm k_{B}\,{baryon}^{-1})$ & 8 (fixed) & 6.1--9\\
$R_{\rm d}\; ({\rm km})$ & $\xi_{\rm R}(M_{\rm BH})$ & $\xi_{\rm R}(M_{\rm BH}) \pm20\%$\\
\hline
Number of simulations & 30 & 70\\
\end{tabular}
\end{ruledtabular}
\end{table}

Table~\ref{tab:param_ranges} summarizes the two datasets and the input parameter ranges, and Appendix~\ref{AppC} contains a detailed list of the simulations performed. The first set (Dataset~1) 
contains 30 simulations and varies three parameters: the post-merger black hole mass $M_{\rm BH}$, the initial disk mass $M_{\rm d}$, and the viscosity parameter $\alpha$. Viscosity parameterizes
our uncertainty about initial magnetic field configuration, 
while BH and disk mass are the most important quantities
influencing disk ejecta mass.
The other parameters are fixed at representative values. For the initial density peak radius, 
we utilize a piecewise linear function based on values from \citetalias{fernandez2020} 
\begin{equation}
\label{eq:R_d}
\xi_{\rm R}(M_{\rm BH}) = 
\begin{cases} 
50                                                       &  \frac{M_{\rm BH}}{M_\odot} \leq 5 \\
50 + 10 \left( \frac{1}{3}\frac{M_{\rm BH}}{M_\odot} - \frac{5}{3} \right)  & 5 < \frac{M_{\rm BH}}{M_\odot} \leq 8 \\
60 + 30 \left( \frac{1}{2}\frac{M_{\rm BH}}{M_\odot} - 4 \right)          & 8 < \frac{M_{\rm BH}}{M_\odot} \leq 10 \\
90 + 30 \left( \frac{1}{5}\frac{M_{\rm BH}}{M_\odot} - 2 \right)         & 10 < \frac{M_{\rm BH}}{M_\odot} \leq 15 
\end{cases}
\end{equation}
and set $R_{\rm d} = \xi_{\rm R}$\,km. Specifying this radius is equivalent to setting
the torus specific angular momentum, $\sim \sqrt{GM_{\rm BH} R_{\rm d}}$. Realistic merger simulations
produce disks with a range of specific angular momenta (e.g., \cite{most2021}), and the choices of
\citetalias{fernandez2020} were guided by simulation-based estimates.
The reduced parameter space of Dataset~1 allows development of an emulator suited for simple post-merger models.

A second dataset of 70 additional simulations (Dataset~2) extends the input parameter space to seven dimensions by varying the black hole spin $\chi_{\rm BH}$, the initial electron fraction $Y_{\rm e,ini}$, and the initial entropy $s_{\rm ini}$, in addition to BH mass, disk mass, and viscosity parameter. 
The radius of initial density maximum $R_{\rm d}$ is allowed to randomly vary by $20\%$ relative to Eq.~(\ref{eq:R_d}).
These 7 parameters fully specify each hydrodynamic simulation.
While BH spin is a direct outcome of the merger, the initial electron fraction and entropy, 
like $R_{\rm d}$, are nuisance parameters tied to the choice of initial condition.
Nevertheless, these quantities
allow accounting for uncertainties in physical dependencies 
(e.g., fidelity of dynamical merger simulations) that impact the 
evolution of the disk, which in turn affects the mass, velocity, and composition of the ejecta.

Dataset~2 is created as an independent configuration that 
fully covers the entire parameter space. 
Standard LHS requires both total sample size and parameter boundaries 
to be fixed ab-initio. Thus, the first dataset cannot simply serve as a baseline for the second. 
Regridding or adding new parameters to an existing 
LHS design can disrupt its one-dimensional projection property 
and create overlapping lattice intervals if not done with care (e.g., \cite{boschini2025}). Although this independence in construction 
allows Dataset 2 to be used as a standalone training set, 
we do not retain it as a separate production emulator. Instead, we utilize a nested sampling structure, where we combine Dataset~1 with Dataset~2. This strategy takes advantage of the increased sampling density of the initial 3 parameters while maintaining full coverage of the higher-dimensional parameter space.

Our primary targets for emulation are the fraction of the disk ejected, the asymptotic velocity of the ejecta, and the lanthanide mass fraction. We additionally emulate the mass-weighted mean radial velocity and mean electron fraction. The main analysis focuses on the three primary targets, while the results for the two secondary targets are presented in Appendix~\ref{AppB}. The emulated targets are the standard inputs for kilonova models within most Bayesian inference frameworks (e.g., \cite{coughlin2019,raaijmakers2021,breschi2024,ristic2025}). The ejecta mass, velocity, and opacity determine the kilonova luminosity and duration \cite{arnett1982, li1998, metzger2010}. The opacity in turn is determined primarily by 
the ejecta composition \cite{kasen2013,tanaka2013,fontes2015}. 

The ejecta fraction,
\begin{equation}
\label{eq:fdisk}
f_{\rm disk} = \frac{M_{\rm ej}}{M_{\rm d}}
\end{equation}
quantifies the efficiency of mass unbinding from the post-merger accretion disk.
For each simulation, we compute the ejected mass $M_{\rm ej}$ by time-integrating the net outward mass flow rate at the extraction radius $r_{\rm ext}$, considering only material with positive Bernoulli parameter (i.e., unbound from the BH).

As an estimate for the average ejecta velocity when homologous expansion is reached, 
we compute the asymptotic velocity at infinity
\begin{equation}
\label{eq:v_inf}
\langle v_\infty \rangle = \sqrt{\frac{2E_{\rm ej}}{M_{\rm ej}}},
\end{equation}
where $E_{\rm ej}$ is the total energy of the unbound ejecta expelled through $r_{\rm ext}$.
For consistency with the disk outflow literature, we also calculate the 
mass-weighted mean radial velocity at the end of the simulation:
\begin{equation}
\label{eq:v_mean}
\langle v_{\rm r} \rangle = \frac{1}{M_{\rm ej}} \sum_{i} v_{{\rm r},i} \, \Delta M_{{\rm ej},i},
\end{equation}
where we divide the unbound mass ejected through the extraction radius $r_{\rm ext}$ 
into $30$ logarithmically-spaced radial velocity bins $i$ (with $v_{{\rm r},i}$ the bin-center velocity), 
and compute the mean of the distribution over 
all bins. In general, $\langle v_\infty\rangle > \langle v_{\rm r} \rangle$ since
the former assumes full conversion of internal energy to kinetic energy through adiabatic expansion.

As a primary measure of ejecta composition, we compute the average lanthanide mass fraction 
$\langle X_{\rm La}\rangle$ from tracer particles post-processed with {\tt SkyNet}, 
at a time of one week after merger. This timescale is chosen given expected kilonova durations.
For each particle, the lanthanide fraction 
is obtained by adding 
up the mass fraction of elements with atomic number 
$57 \leq Z \leq 71$, 
summing over mass numbers $A$ for each $Z$ (i.e., all isotopes of each element contribute to the mass fraction). 
We only consider particles that move out beyond the extraction radius $r_{\rm ext}$ and have positive Bernoulli parameter.

Since some surrogate kilonova models employ the average electron fraction as a measure of 
ejecta composition (e.g., \cite{ristic2022,koehn2025}),
we also calculate the mass-weighted average electron fraction at the end of the simulation
\begin{equation}
\label{eq:ye_mean}
\langle Y_e \rangle = \frac{1}{M_{\rm ej}} \sum_{i} Y_{{\rm e},i} \, \Delta M_{{\rm ej},i},
\end{equation}
where we bin the unbound ejecta flowing through $r_{\rm ext}$ linearly in $Y_e$, and compute the 
mean of the distribution.

\begin{table*}[t]
\centering
\caption{Neural network hyperparameters used by the emulators trained on Dataset~1 and the Full Dataset. All models use the AdamW optimizer and gradient clipping at unity (except $\langle Y_e\rangle$ for the Full Dataset, which clips at 0.5). 
``Sm.-$L_1$" denotes Smooth-$L_1$, and ``rel." denotes a loss evaluated using relative residuals.
For $v_{\infty}$ in the Full Dataset, the network has $1\times 64$ layer followed by a $1\times 32$ layer. 
}
\label{tab:hyperparameters}
\scriptsize
\setlength{\tabcolsep}{3.5pt}
\renewcommand{\arraystretch}{1.2}
\begin{ruledtabular}
\begin{tabular}{l ccccc ccccc}
& \multicolumn{5}{c}{Dataset~1} & \multicolumn{5}{c}{Full Dataset} \\
\cline{2-6} \cline{7-11}
Hyperparameter & $f_{\rm disk}$ & $v_{\infty}/c$ & $X_{\rm La}$ & $v_{\rm r}/c$ & $\langle Y_{\rm e}\rangle$ & $f_{\rm disk}$ & $v_{\infty}/c$ & $X_{\rm La}$ & $v_{\rm r}/c$ & $\langle Y_{\rm e}\rangle$ \\
\hline
Hidden structure & $3\times64$ & $1\times256$ & $2\times128$ & $1\times128$ & $1\times128$ & $3\times64$ & $1\times (64,32)$ & $1\times128$ & $1\times128$ & $1\times128$ \\
Activation & SiLU & SiLU & SiLU & SiLU & SiLU & SiLU & tanh & SiLU & SiLU & SiLU \\
Dropout & 0.20 & 0.10 & 0.15 & 0.30 & 0.05 & 0.20 & 0.05 & 0.15 & 0.30 & 0.10 \\
Target transform & raw & $\log_{10}$ & $\log_{10}$ & raw & raw & raw & $\log_{10}$ & $\log_{10}$ & raw & raw \\
Data loss & rel. Huber & rel. L1 & rel. L1 & rel. L1 & L1 & rel. Huber & Sm-L1 & L1 & rel. L1 & log-cosh \\
Learning rate & $1\times10^{-2}$ & $8\times10^{-3}$ & $5\times10^{-3}$ & $8\times10^{-3}$ & $3\times10^{-3}$ & $10^{-2}$ & $2\times10^{-3}$ & $1\times10^{-2}$ & $8\times10^{-3}$ & $1\times10^{-2}$ \\
Weight decay & $5\times10^{-2}$ & $3\times10^{-3}$ & $1\times10^{-5}$ & $1\times10^{-5}$ & $0$ & $5\times10^{-2}$ & $1\times10^{-2}$ & $5\times10^{-2}$ & $10^{-5}$ & $1\times10^{-5}$ \\
Scheduler & cosine & cosine & constant & constant & cosine & cosine & cosine & warm rests. & constant & cosine \\
\end{tabular}
\end{ruledtabular}
\end{table*}

%------------------------------------------------------------------
\subsection{Emulation Methodology \label{sec:emulator}}

The machine learning emulator treats the mapping from initial conditions to final ejecta properties as a supervised multivariate regression problem. This approach is well established in astrophysics 
(e.g., \cite{kerzendorf2020}).
Related neural networks have recently been used for accelerating neutron star structure calculations \cite{reed2024}, 
stellar nuclear burning \cite{grichener2025} and r-process heating \cite{just2025}, 
conservative-to-primitive variable conversion in relativistic hydrodynamics \cite{mudimadugula2025}, 
and Bayesian analyses of kilonova and afterglow models \cite{koehn2025}.

We construct two independent emulators, corresponding to Dataset~1 (30 simulations) and the combined Full Dataset (100 simulations). Each emulator is trained and evaluated only on its corresponding simulations. This allows us to examine how predictive performance changes with the number of simulations and dimensionality of the sampled parameter space.

Each simulation acts as a separate training sample linking a single input vector $\mathbf{x}$ to a target value $y$. 
The emulator version trained on Dataset~1 includes four input quantities:

\begin{equation}
    \mathbf{x}_{\rm D1} = \{M_{\rm BH},M_{\rm d},\alpha,C_{\rm d}(M_{\rm BH})\}.
\end{equation}
The fourth input is the disk compactness (\citetalias{fernandez2020}), defined as
\begin{equation}
\label{eq:compactness}
C_{\rm d} \equiv \left(\frac{M_{\rm BH}}{5M_\odot}\right)\left(\frac{50\,{\rm km}}{R_{\rm d}}\right),
\end{equation}
which is a measure of the gravitational potential at the initial torus density peak, and
where the normalization is chosen for numeric convenience. This parameter is not sampled 
independently (cf. Eq.~\ref{eq:R_d}), but is provided as a separate input feature to make the 
nonlinear dependence explicit to the emulator.

For the emulator trained on the Full Dataset,
we calculate $C_{\rm d}$ from the BH mass and the supplied disk radius $R_{\rm d}$. The latter can vary by $\pm 20\%$ 
about the value prescribed by Eq.~(\ref{eq:R_d}), otherwise the input is flagged as an extrapolation. 
The network also takes the initial entropy, initial electron fraction, and BH spin as inputs:
\begin{equation}
    \mathbf{x}_{\rm Full}
    =\{M_{\rm BH},M_{\rm d},\alpha,C_{\rm d},s_{\rm ini},Y_{\rm e,ini},\chi_{\rm BH}\}.
\end{equation}

All feature transformations and standardization parameters are determined using only the training portion of 
a cross-validation fold (e.g, \cite{hastie2009}). This ensures no information from the held-out simulations will enter the fitted model. For each input space, we emulate our three primary scalar outputs $f_{\rm disk}$, $\langle v_{\infty} \rangle$ and $\langle X_{\rm La}\rangle$, along with the two secondary outputs $\langle v_{\rm r}\rangle$ and $\langle Y_e\rangle$. Within each emulator, we train and assess each target-specific model independently. While the emulation framework can be extended to vector-valued targets (e.g., \cite{donaldmccann2022}), we restrict the present analysis to scalar outputs only. 

%...........................................................
\subsubsection{Network Architecture and Training Loop Mechanics}

Regression is carried out using the multilayer perceptron (MLP; \cite{rosenblatt1958,widrowhoff1960,rumelhart1986}) method. This is 
a fully connected feed-forward neural network that maps the inputs through a sequence of hidden layers. 
Within each layer, every neuron forms a weighted combination and applies a nonlinear activation function, 
allowing the network to approximate the nonlinear relationship between the initial disk parameters and 
the final ejecta properties.

We use target-specific objective functions to maintain numerical stability. 
A commonly used objective is the mean squared error (MSE) 
\begin{equation}
\label{eq:MSE_standard}
L_{\rm MSE} = \frac{1}{N}\sum_{i=1}^{N} (\hat{y}_i - y_i)^2,
\end{equation}
where $\hat y_i$ is is the prediction and $y_i$ the training data sample $i$. We find however that a 
single objective function was not optimal across all outputs and datasets (see e.g., \cite{liemohn2021}). 
We therefore tested several alternatives to MSE, including $L_1$ loss, Smooth-$L_1$ loss, log-cosh loss, and relative forms of the $L_1$ and Huber losses (e.g., \cite{huber1964, girshick2015, demyttenaere2016}). The $L_1$ loss minimizes the mean absolute error and is less strongly influenced by large residuals compared to MSE.
Smooth-$L_1$ behaves quadratically for small residuals and linearly for large residuals, combining smooth optimization near the minimum, with reduced sensitivity to difficult simulations. Log-cosh has similar behavior but provides a smooth transition between its approximately quadratic and linear regimes.

The loss family was selected independently for each dataset-target pair according to held-out validation performance, with the final choices reported in Table~\ref{tab:hyperparameters}.
For the targets where fractional accuracy was more informative, we evaluated 
the $L_1$ loss or Huber loss using the relative residual. These relative objectives give comparable importance to similar percentage errors across the target range, although they can overemphasize targets with very small denominators. 

Target transformations are selected in the same manner. The lanthanide mass fraction 
spans several orders of magnitude and is therefore always modeled as $\log_{10}\langle X_{\rm La}\rangle$. Similarly, $\langle v_\infty \rangle/c$ is also logarithmically transformed for both datasets.
The ejected disk fraction, mass-weighted mean radial velocity, and final electron fraction are modeled in linear space for both datasets.
These decisions were made according to held-out performance.

The selected networks use either the SiLU or hyperbolic-tangent activation function. SiLU, $\phi(x)=x/[1+\exp(-x)]$, provides a smooth, weakly non-monotonic response with non-zero gradients over a broad range, while $\tanh(x)$ is bounded and zero-centred.

All networks are optimized with AdamW \cite{loshchilov2019}. Learning rate, weight decay, dropout,
and scheduling are configuration dependent (cf. Table~\ref{tab:hyperparameters}; the selected schedulers are constant, cosine-annealed, or cosine warm-restart schedules). Gradients are clipped at unity, except for the Full Dataset final electron fraction, which uses clipping at $0.5$.

%...........................................................
\subsubsection{Model Selection and Cross-Validation}

Because each simulation is expensive and our dataset is limited in size,
model development uses repeated held-out screening and refinement, followed by a frozen confirmation stage
(e.g., \cite{burman1989,arlot2010}). We select one configuration and training duration per dataset-target pair 
using held-out accuracy and stability across resampled splits. 
Individual random seeds are not selected by their test performance.

For each dataset-target pair, the selected target-specific model is trained using ten cross-validation folds, and five predefined initialization seeds per fold. This produces 50 checkpoints per target. Each checkpoint excludes one fold, so every simulation receives an out-of-fold prediction from five networks that did not train on it. 
The independent neural networks trained across these cross-validation folds are preserved to form an ensemble 
that makes up the target-specific model (e.g., \cite{goel2007}).  
For a new input, $\mathbf{x}_{*}$, the production prediction for target $t$ is thus
\begin{equation}
    \label{eq:ensemble_mean}
    \bar{y}_{t}(\mathbf{x}_{*})=
    \frac{1}{50}\sum_{m=1}^{50}\hat{y}_{t,m}(\mathbf{x}_{*}),
\end{equation}
with all 50 ensemble members assigned equal weight. 
Cross-validation performance statistics use these held-out ensemble means.

For the same input, the dispersion among the target-specific ensemble members is quantified by
\begin{equation}
    \sigma_{{\rm ens},t}(\boldsymbol{x}_*)
    =
    \left[
    \frac{1}{50}
    \sum_{m=1}^{50}
    \left(
    \hat{y}_{t,m}(\boldsymbol{x}_*)
    -
    \bar{y}_{t}(\boldsymbol{x}_*)
    \right)^2
    \right]^{1/2}.
    \label{eq:ensemble_dispersion}
\end{equation}
Note that this quantity provides an internal measure of disagreement among the ensemble members,
not a calibrated predictive uncertainty.

The public emulator flags a prediction as extrapolated if any network feature lies outside its sampled range. 
A separate boundary flag is raised if any input feature remains within its sampled range (inclusive) 
while lying within $5\%$ of the total interval span from either endpoint.
We also define a reference dispersion threshold for each dataset and target, precomputed as the 95th percentile of 
the ensemble dispersions over the simulation inputs (Eq.~\ref{eq:ensemble_dispersion}). At each emulator call, 
a third flag is raised whenever the ensemble dispersion at the requested input exceeds this threshold for any target.
All three flags are advisory, as the emulator returns predictions for any input.

All neural-network models, together with their training and ensemble-inference procedures
were implemented using {\tt PyTorch} \cite{paszke2019pytorch} and {\tt scikit-learn} \cite{scikit-learn},
with assistance from {\tt Gemini} version 2.5 \cite{gemini2.5} for assembling the workflow. 
All generated code was inspected by the authors.

%%%%%%%%%%%%%%%%%%%%%%%%%%%%%%%%%%%%%%%%%%%%%%%%%%%%%%%%%%%%%%%%%%%%%%%
\section{Results\label{sec:results}}

\begin{figure*}[!]
\centering
\includegraphics*[width=\textwidth]{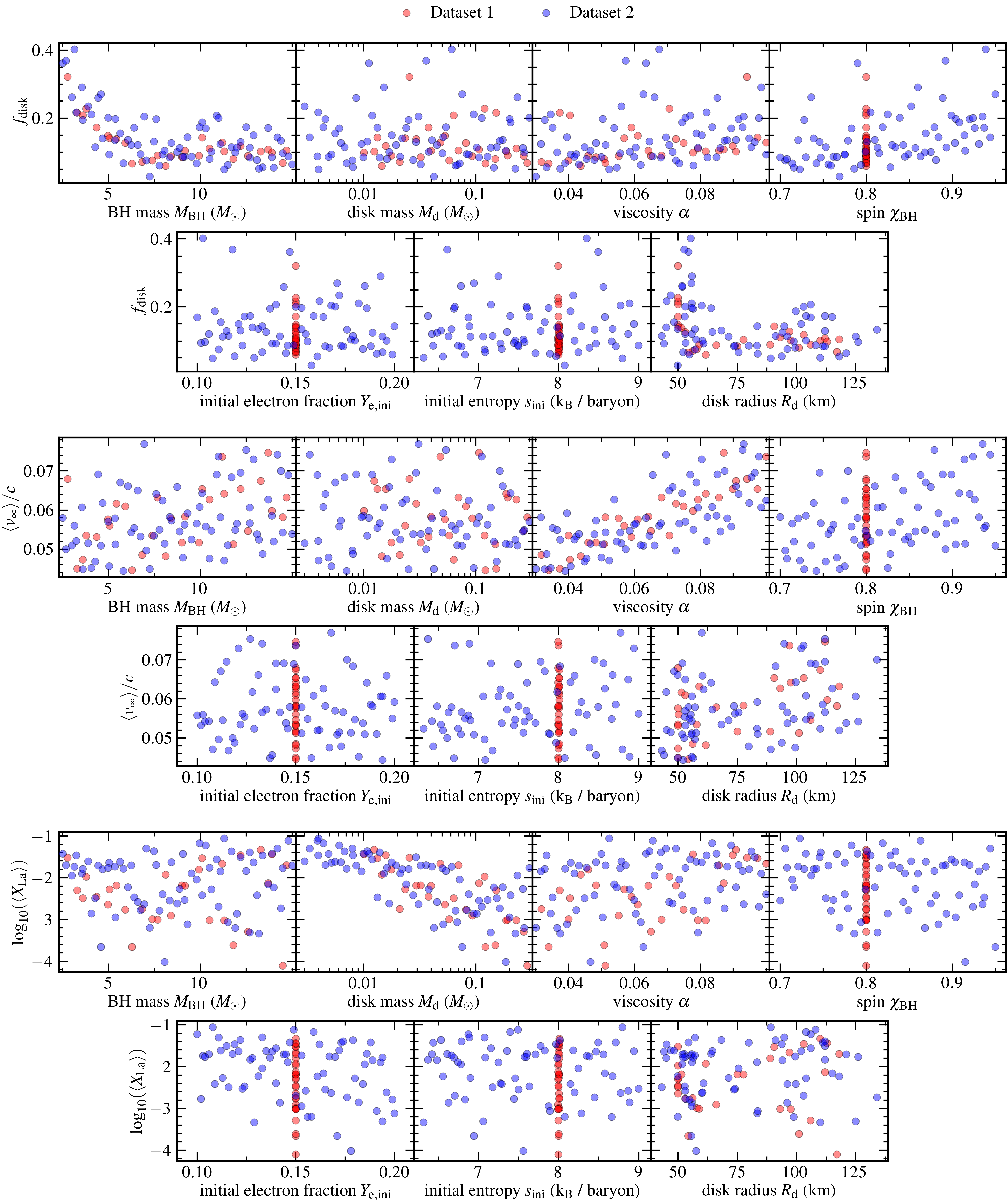}
\caption{
Training datasets for emulation. Each point shown is obtained by running and post-processing
a hydrodynamic disk outflow simulation, see Appendix~\ref{AppC} for numeric values. The y-axes show the 3 primary targets for emulation: 
$f_{\rm disk}$ (rows 1-2), $\langle v_\infty\rangle$ (rows 3-4), and $\langle X_{\rm La}\rangle$ (rows 5-6). 
For each target, the x-axes show the 7 input parameters listed in 
Table~\ref{tab:param_ranges}. Note that Dataset 1 (red circles) varies only 3 input parameters independently,
whereas Dataset 2 (blue circles) varies all parameters. 
}
\label{fig:full_dataset}
\end{figure*}

\begin{figure*}[!]
\centering
\includegraphics*[width=0.7\textwidth]{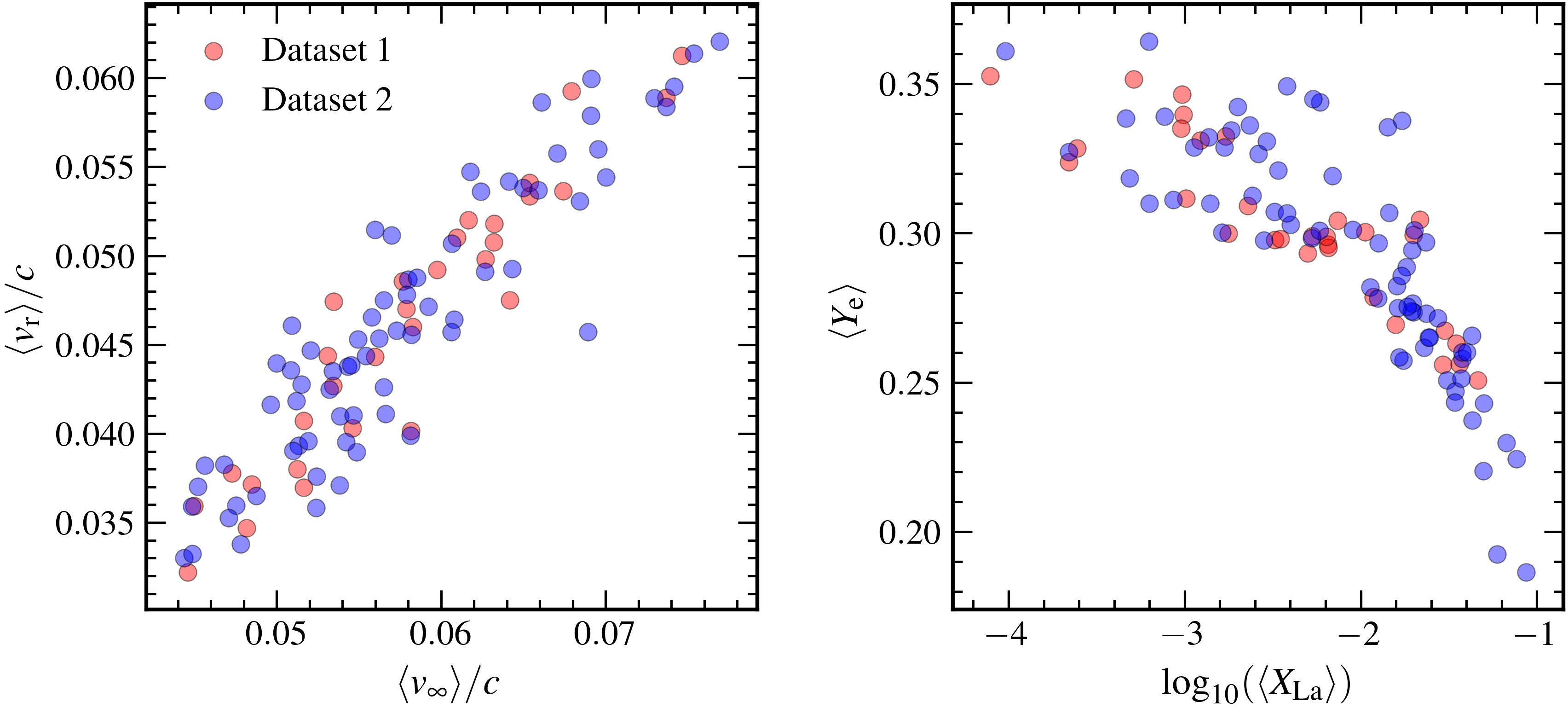}
\caption{
Secondary targets for emulation $\langle v_{\rm r}\rangle$ (left, Eq.~\ref{eq:v_mean}) and 
$\langle Y_e\rangle$ (right, Eq.~\ref{eq:ye_mean}) versus 
the corresponding primary targets $\langle v_\infty\rangle$ and $\langle X_{\rm La}\rangle$, respectively,
for the two training datasets (Fig.~\ref{fig:full_dataset}, Table~\ref{tab:param_ranges}).
Quantities are strongly correlated with each other. Details on the emulation of the secondary targets are
provided in Appendix~\ref{AppB}.
}
\label{fig:vel_composition_comparison}
\end{figure*}

%-----------------------------------------------
\subsection{Disk Outflow Simulations\label{sec:hydro_results}}

Figure~\ref{fig:full_dataset} shows $f_{\rm disk}$, 
$\langle v_\infty\rangle$, and $\langle X_{\rm La}\rangle$ for each simulation from Dataset~1 and Dataset~2, as functions of the initial disk parameters.  Each LHS set provides approximately uniform, volume-filling coverage of its parameter space without placing any simulations on regularly aligned combinations of
parameters\footnote{This is the key distinction between our Dataset 1 and
the sample of \citetalias{fernandez2020}. The latter varies primarily disk and BH mass, and has a comparable number of simulations.}. 
The datasets span overlapping ranges in $M_{\rm BH}$, $M_{\rm d}$, and $\alpha$, but were generated independently and do not contain any identical parameter combinations. The vertical concentrations at $\chi_{\rm BH}=0.8$, $Y_{\rm e,ini}=0.15$, and $s_{\rm ini}=8\,k_{\rm B}$ per baryon reflect the quantities held fixed in Dataset 1 (Table~\ref{tab:param_ranges}). The additional $\pm20\%$ variation imposed on to the disk radius is likewise visible in the broader, more dispersed sampling of $R_{\rm d}$ in Dataset~2.

The datasets exhibit a few obvious trends. The ejected fraction increases sharply toward lower black hole masses, with one model 
exceeding $40\%$ of its initial disk mass. This follows from the shallower gravitational potential of these systems, which allows viscous heating and nuclear recombination to unbind a larger fraction of the disk (\citetalias{fernandez2020}). To our knowledge, the largest ejection efficiencies in our dataset exceed any previously reported for comparable long-term viscous-hydrodynamic calculations of BH accretion disks, and approach the  values obtained in magnetohydrodynamic simulations 
(e.g., \cite{fernandez2019}). The apparent dependence on $R_{\rm d}$ is related to the 
BH mass dependence given Equation~(\ref{eq:R_d}).

Increasing the viscosity parameter results in a larger ejected fraction and a faster outflow. In particular, the positive correlation between $\alpha$ and $\langle v_\infty\rangle$ is the clearest approximately monotonic relation in the figure. This is consistent with more efficient angular-momentum transport and stronger viscous heating, which drives more energetic disk outflows. 

The average lanthanide fraction $\langle X_{\rm La}\rangle$ shows a weak monotonic dependence on the initial disk mass, but otherwise no simple dependence on any one input parameter, while varying over approximately three orders of magnitude. The final composition depends on the combined density, temperature, expansion, and weak interaction histories of the ejecta 
instead of just on the initial electron fraction or entropy of the disk.

Figure~\ref{fig:vel_composition_comparison} shows the respective 
relation between primary and secondary targets in the two simulation datasets. There is a clear correlation between 
the asymptotic velocity at infinity and the average velocity at the end of the simulation: most of the energy
is already kinetic by the time the ejecta reaches $r=r_{\rm ext}$, 
with subsequent adiabatic expansion adding only a moderate correction to the velocity (here
we do not include additional effects due to non-equilibrium $r$-process heating of the ejecta over longer
timescales, which can impart an additional velocity boost \cite{just2025,ma2025}). Likewise, there is a clear correlation, albeit with
some scatter, between the average lanthanide fraction and the average electron fraction of the ejecta at the end of the simulation.

Each panel in Figure~\ref{fig:full_dataset} is only a one-dimensional projection of a multidimensional parameter space, so the observed scatter does not imply an absence of physical dependencies. The overall mapping between input parameters and output quantities is nonlinear and cannot be represented adequately by simple one-parameter fitting relations. This behavior motivates the use of a flexible multivariate emulator.

\begin{figure*}[t]
\centering
\includegraphics*[width=\textwidth]{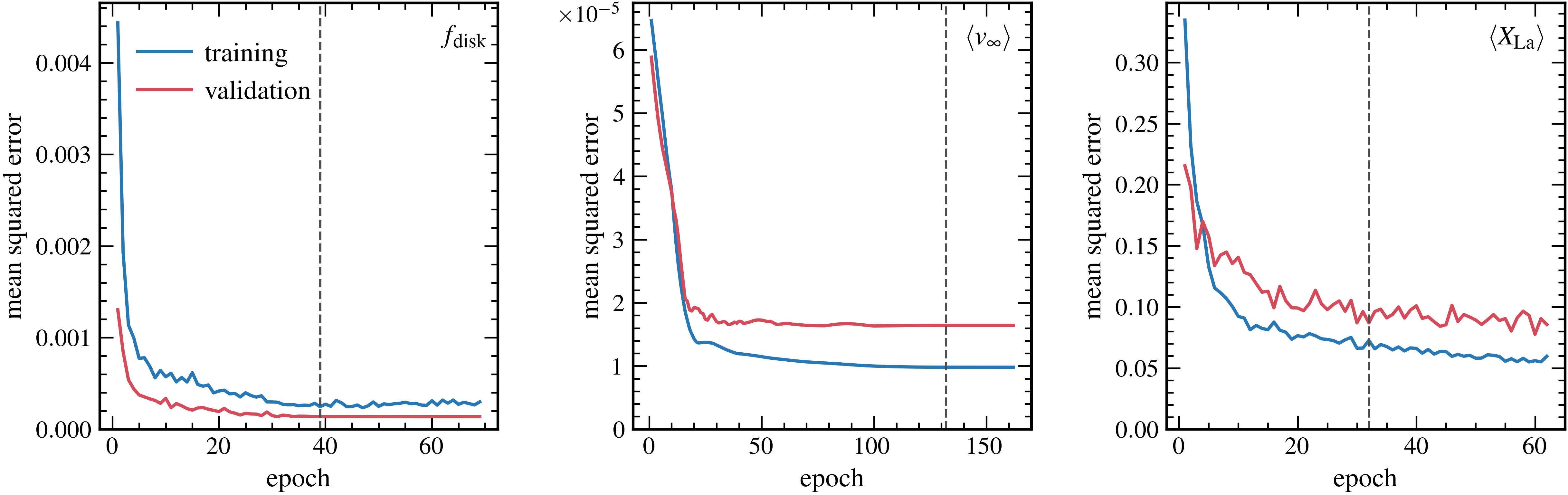}
\caption{Median training (blue) and validation (red) loss for the three primary targets (as labeled on each panel) of the emulator trained on the Full Dataset. Curves are median histories across the 50 ensemble members (10 cross-validation folds and five initialization seeds each) that comprise the final ensemble for that target. Vertical dashed lines mark the production epoch at which the final model checkpoints were retained for inference. 
}
\label{fig:train_val_loss}
\end{figure*}

%-----------------------------------------------
\subsection{Emulator Validation \label{sec:validation}}

Figure \ref{fig:train_val_loss} shows the training histories of the Full Dataset emulator. For each target, the training and validation losses decrease rapidly during the initial epochs and then reach a plateau. The adopted production epochs occur after the initial reduction in validation loss, but before additional training produces a noticeable separation between the training and validation curves. This behavior is clearest for $\langle X_{\rm La}\rangle$, for which the validation loss becomes approximately stalled while the training loss continues to decrease. This divergence would lead to overfitting if a later production epoch was selected.

\begin{figure*}[t]
\centering
\includegraphics*[width=\textwidth]{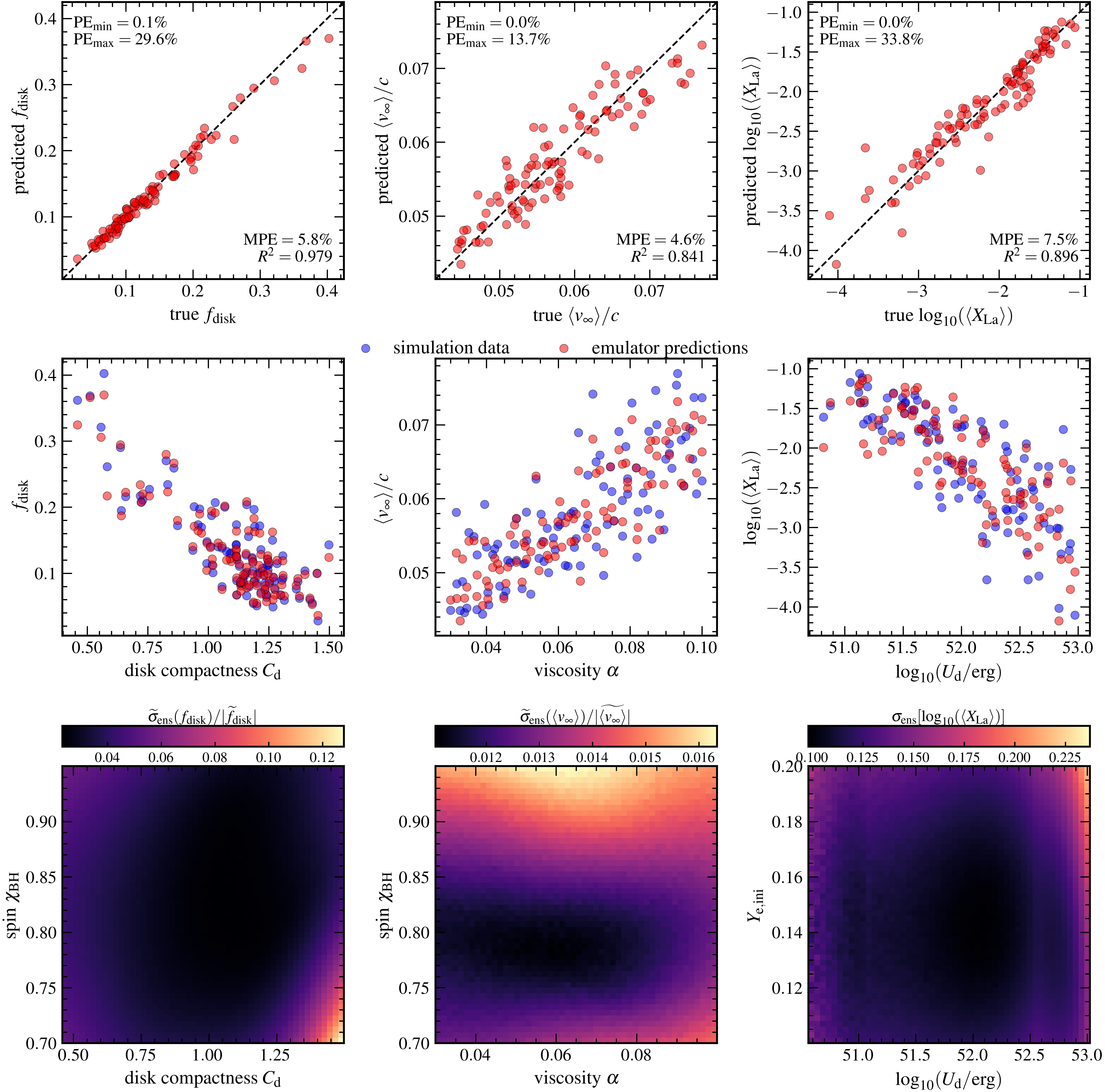}
\caption{Summary of the production emulator configuration trained on the Full Dataset, showing ejected fraction $f_{\rm disk}$ (left), mean velocity $\langle v_{\infty}\rangle$ (middle), and average lanthanide fraction 
$\langle X_{\rm La}\rangle $ (right). \emph{Top:} 
emulator predictions vs. simulation values for the 
same input parameters, with dashed lines indicating exact agreement. The minimum percent error (PE), 
maximum PE and mean PE (MPE), 
as well as the coefficient of determination ($R^2$) are shown in each panel. \emph{Middle:} 
simulation data (blue) and emulator predictions (red) vs. the dominant input parameter for each target (cf. Fig.~\ref{fig:spearman_lhd100},
Eqs.~\ref{eq:compactness}-\ref{eq:ugrav_disk}). \emph{Bottom:} median ensemble standard deviation $\sigma_{\rm ens}$ (Eq.~\ref{eq:ensemble_dispersion}; normalized by the median emulator prediction for $f_{\rm disk}$ and $\langle v_{\infty}\rangle$) as a function of the dominant input parameter and black hole spin or $Y_{\rm e,ini}$, with the remaining inputs marginalized over. Tildes denote medians within each bin. 
}
\label{fig:3x3_lhd100}
\end{figure*}

\begin{figure*}
\includegraphics*[width=\textwidth]{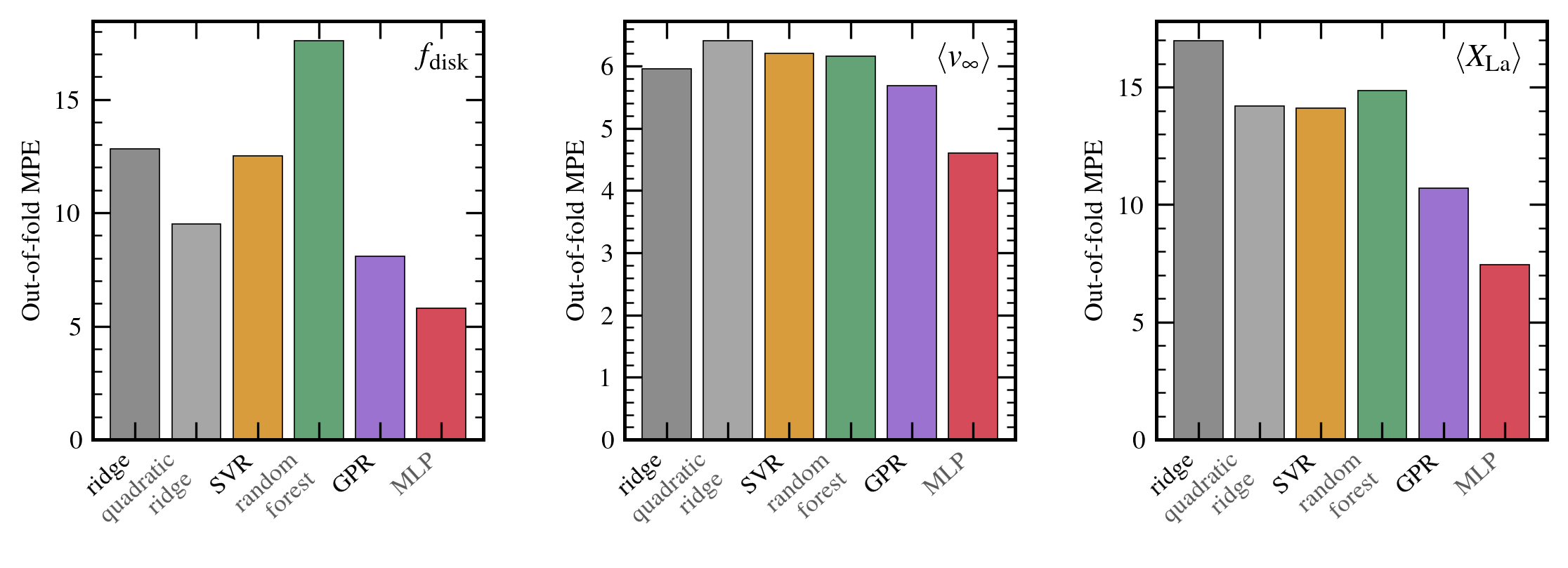}
\caption{Out-of-fold MPE for six regression methods trained on the Full Dataset. Results are shown independently for the three primary targets: $f_{\rm disk}$ (left), $\langle v_{\infty}\rangle$  (middle), and $\langle X_{\rm La}\rangle$ (right). All methods are evaluated using the same predefined cross-validation partitions.
}
\label{fig:model_comparison}
\end{figure*}

The predictive accuracy of the production version of the Full Dataset emulator is summarized in Figure~\ref{fig:3x3_lhd100}. 
As shown in the top row, the out-of-fold mean percentage error (MPE) is $5.8\%$ for $f_{\rm disk}$, $4.6\%$ for 
$\langle v_{\infty}\rangle$, and $7.5\%$ for $\log_{10}\langle X_{\rm La}\rangle$. The corresponding coefficients of determination 
($R^2$) are $0.979$, $0.841$ and $0.896$, respectively. The lower $R^2$ obtained for the asymptotic velocity is partly a consequence of its comparatively narrow physical range: the absolute residuals stay small, and its MPE is the lowest of the three Full Dataset targets. The lanthanide fraction, despite spanning approximately three orders of magnitude, is recovered without any systematic offset in logarithmic space. 

The largest percentage residual occurs for the 
lanthanide fraction, for which the maximum error is $33.8\%$. This value is associated with the low-$X_{\rm La}$ regime, where the emulator does not have many points to learn from (this arises from abundances dropping steeply above the second r-process peak). The overall agreement remains substantially better over the majority of parameter space, as reflected by the MPE and $R^2$.

The middle row of Figure~\ref{fig:3x3_lhd100} compares the Full Dataset with emulator predictions 
for the same inputs, as a function of select parameters 
(we elaborate on this choice in Sec.~\ref{sec:applications}). Ejecta
fraction is shown as a function of the disk compactness $C_{\rm d}$ (Eq.~\ref{eq:compactness}).
The lanthanide fraction is shown as a function of an initial gravitational
energy parameter of the disk, which we define as
\begin{eqnarray}
U_{\rm d} & \equiv & \frac{GM_{\rm BH} M_{\rm d}}{R_{\rm d}}\nonumber\\ 
&& \simeq 3\times 10^{52}\,{\rm erg} \left(\frac{M_{\rm BH}}{5M_\odot}\right)
\left(\frac{50\,{\rm km}}{R_{\rm d}}\right)
\left(\frac{M_{\rm d}}{0.11M_\odot}\right).\nonumber\\
\label{eq:ugrav_disk}
\end{eqnarray}
Since the initial torus has a finite extent,
$U_{\rm d}$ does not exactly match the actual gravitational energy of the disk. 
This quantity is proportional to the compactness times the disk mass, $U_{\rm d}\propto C_{\rm d} M_{\rm d}$.
No significant coherent offset between the predictions and simulations is apparent along the dominant input directions.

To examine the emulator throughout the input domain without extrapolation, we generate an independent set of 
$25$ million 
parameter combinations using LHS within the minimum and maximum values of each Full Dataset input. This provides uniform one-dimensional coverage while allowing all seven inputs to vary jointly. We evaluate the Full Dataset emulator at these points, and hereafter refer to this procedure as our \emph{dense sampling}. 

The bottom row of Figure~\ref{fig:3x3_lhd100} illustrates the ensemble dispersion, obtained by applying the emulator to our dense sampling for each target, as a function of two dominant input parameters. For $f_{\rm disk}$ and $\langle v_{\infty}\rangle$, the quantity shown is the median of the ensemble standard deviation (Eq.~\ref{eq:ensemble_dispersion}) 
divided by the median emulator prediction within each bin,
marginalized over the other input parameters not shown. For $\langle X_{\rm La}\rangle $, the median ensemble standard deviation is shown directly because logarithmic differences already provide a relative measure. 
This quantity provides an internal measure of disagreement among the ensemble members, and hence of model sensitivity to specific input parameter combinations.

For all targets, the dispersion is larger at the boundaries of the input domain, reaching values up to $\sim 2-3$ times the MPE for the target, and
decreasing to a minimum (of the order of the MPE) in intermediate regions. In addition, there are regions of enhanced dispersion in the boundary regions, such as the high-compactness
and low-spin corner for $f_{\rm disk}$, which corresponds to low ejected fraction.
The higher dispersion near the boundaries is to be expected, as 
the training data provides less support on one side of the prediction point. 

\begin{figure*}[t]
\centering
\includegraphics*[width=\textwidth]{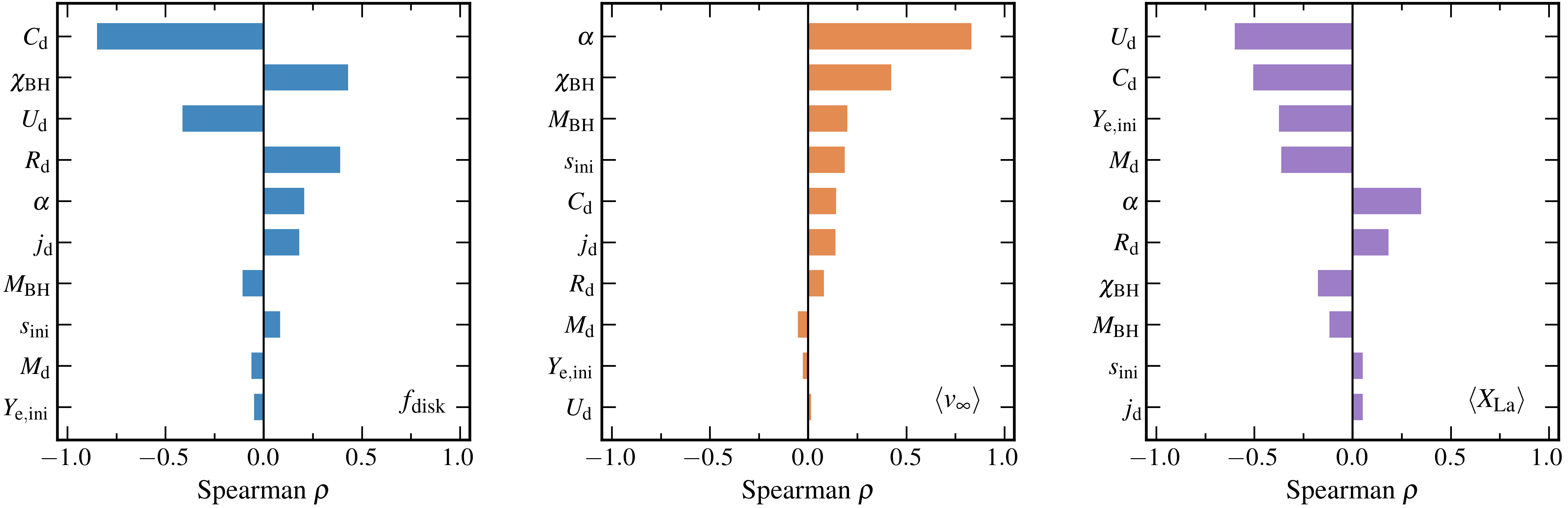}
\caption{Spearman rank correlations between input parameters and emulator predictions $f_{\rm disk}$ (left), $\langle v_{\infty} \rangle$ (middle) and $\langle X_{\rm La}\rangle$ (right), indicating strength of the dependence. Correlations are calculated using our dense sampling of the Full Dataset input domain, as defined in the text. 
Input parameters in each panel are ordered from largest to smallest magnitude of the correlation coefficient $\rho$, with the sign of $\rho$ indicating the overall direction of the corresponding relationship. 
}
\label{fig:spearman_lhd100}
\end{figure*}

As an additional test of the selected emulator architecture, we compare the target-specific MLP models of the production emulator
trained on the Full Dataset against a variety of common sparse data techniques: 
linear and quadratic ridge regression \cite{hoerl1970}, 
support-vector regression (SVR; \cite{drucker1997}), random forests \cite{breiman2001}, 
and Gaussian-process regression (GPR; \cite{williams1996}). 
All models were evaluated using the same out-of-fold partitions, with hyperparameter searches applied to the ridge, SVR, and GPR models. As shown in Figure~\ref{fig:model_comparison}, MLP produced the lowest errors for all three primary targets, with the second-best architectures
having MPEs of approximately $8.1\%$, $5.7\%$, and $10.7\%$ for $f_{\rm disk}$, $\langle v_\infty\rangle$, and $\log_{10}\langle X_{\rm La}\rangle$, respectively. This comparison does not imply that an MLP is universally optimal for sparse regression, but shows that its additional nonlinear flexibility improves predictions for the present parameter space without degrading any out-of-fold generalization capabilities.

Regarding the emulator trained on Dataset 1, the out-of-fold performance is stronger than that of the Full Dataset emulator. The MPEs for $f_{\rm disk}, \langle v_{\infty}\rangle$, 
and {$\log_{10}\langle X_{\rm La}\rangle$} are $4.8\%, 4.2\%$, and $7.1\%$ respectively, with corresponding $R^2$ values of $0.987, 0.871$, and $0.909$ (see Appendix~\ref{AppB} for details). The improvement should not be interpreted as a 
greater predictive capability of the Dataset~1 emulator: its input space contains only three independently varied parameters. It excludes several important sources of physical variability, representing a smoother, lower-dimensional mapping. Nevertheless, the Dataset~1 emulator remains applicable when only its three parameters (Table~\ref{tab:param_ranges}) are varied, provided that the other parameters are fixed to the values adopted in Dataset~1 and that the inputs lie within its sampled ranges. The Full Dataset emulator results (Fig.~\ref{fig:3x3_lhd100}) provide a representative assessment of performance across the more realistic parameter space. Dataset~1 validation results are presented in Appendix~\ref{AppB}.

%-----------------------------------------------
\subsection{Application: assessing input parameter dependencies \label{sec:applications}}

Having established the predictive accuracy of the Full Dataset emulator, we use it to sample the disk parameter space much more densely than it is possible with hydrodynamic simulations alone. 
We apply our dense sampling to clarify the relative importance of the different input parameters in determining the key output quantities being emulated.

Figure~\ref{fig:spearman_lhd100} shows the Spearman rank correlation coefficients between the emulator predictions and each input or derived disk quantity. These coefficients measure the strength and direction of an overall monotonic relationship. Using our dense sampling, we calculate the correlations between each primary target and input or derived disk quantity. The strength of the correlation is quantified by the magnitude of the
coefficient $\rho$, and the sign determines the
direction (anti-correlation or correlation for negative or positive value, respectively).

The ejected disk fraction is most strongly anti-correlated with the disk compactness $C_{\rm d}$ (Eq.~\ref{eq:compactness}) with $\rho\simeq-0.85$, consistent with the findings of \citetalias{fernandez2020}. The depth of the gravitational potential $\propto M_{\rm BH}/R_{\rm d}$ determines the energy per unit mass required to unbind material, and given the limited amount of free energy available in differential rotation (tapped by viscous heating) and nuclear energy per unit mass, the compactness becomes the dominant factor determining $f_{\rm disk}$. Since $R_{\rm d}$ is dependent on $M_{\rm BH}$, the positive correlation with disk radius is closely related to the dependence on compactness.

\begin{figure*}[t]
\centering
\includegraphics*[width=\textwidth]{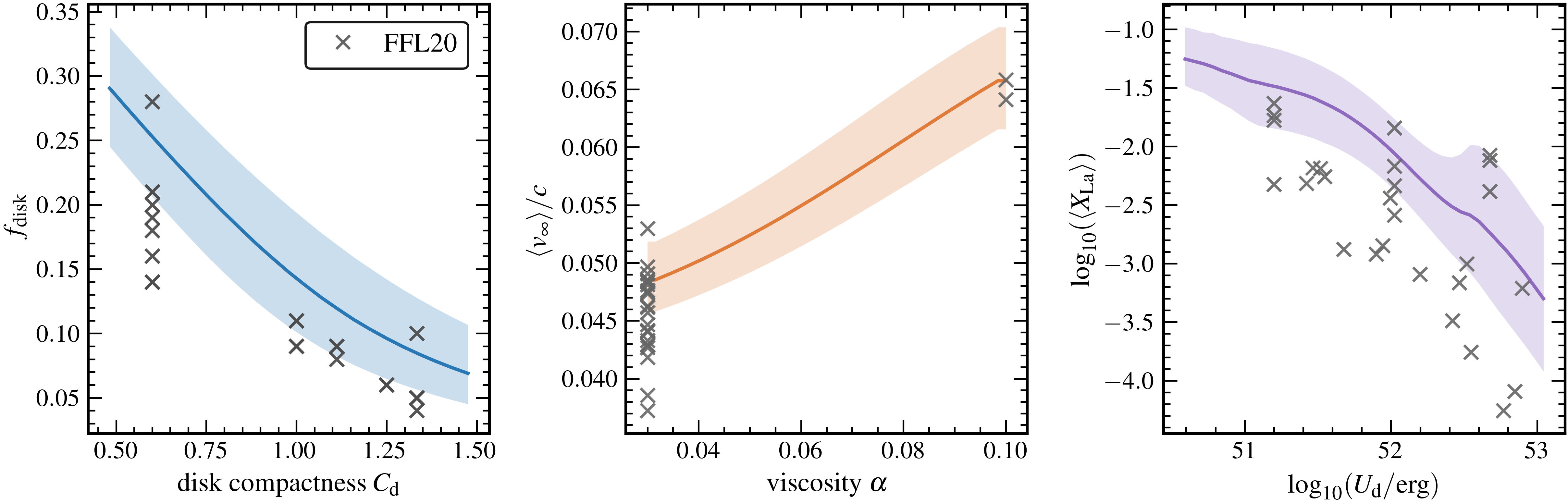}
\caption{Prediction for $f_{\rm disk}$ (left), $\langle v_\infty\rangle$ (middle), and $\langle X_{\rm La}\rangle$ (right) as a function of the corresponding dominant input parameter (Fig.~\ref{fig:spearman_lhd100}), obtained using our dense sampling.  
Solid curves show the median value, while the shaded regions show the 16th - 84th percentile range produced by variation in the remaining inputs. Grey crosses show values from FFL20 \cite{fernandez2020}, which were obtained with an earlier version
of the hydrodynamic code used in our training datasets (see Appendix~\ref{AppA} for details).
}
\label{fig:pred_curve_lhd100}
\end{figure*}

\citetalias{fernandez2020} found a negative correlation between $f_{\rm disk}$ and disk mass for fixed compactness, although
Figure~\ref{fig:spearman_lhd100} shows that $M_{\rm d}$ by itself is sub-dominant compared to other input parameters. Nevertheless, the combination of compactness times disk mass $C_{\rm d}\times M_{\rm d}\propto U_{\rm d}$ is the third most important input parameter determining the ejected disk fraction. All else equal, more massive disks have higher densities, 
resulting in stronger
neutrino emission and a longer time to reach freezeout of weak interactions and onset of disk outflow (\citetalias{fernandez2020}).

The positive correlation with BH spin is consistent with the results of
\cite{fernandez2015,fujibayashi_2020,just_2022}: higher spins imply smaller ISCO radius and more gravitational 
energy converted into thermal energy.
The somewhat weaker positive correlation with strength of viscosity is well-known from early viscous hydrodynamic studies (e.g., \cite{fernandez2013,just_2015,fujibayashi_2018}).
The even weaker dependence of the ejected fraction on initial electron fraction or entropy is consistent
with previous work exploring sensitivity to initial conditions (e.g., \cite{fernandez2017,fujibayashi_2020,just_2022}).

We also assess the dependence of output quantities on the initial specific angular momentum of the disk,
which we quantify by a parameter
\begin{equation}
j_{\rm d}\equiv \sqrt{G M_{\rm BH} R_{\rm d}}\propto R_{\rm d}\sqrt{C_{\rm d}}.
\end{equation}
Like $U_{\rm d}$, this is close but not exactly equal to the specific
angular momentum of the disk, given the pseudo-Newtonian potential (e.g., \cite{fernandez2015}). 
Figure~\ref{fig:spearman_lhd100} shows
that the ejected disk fraction has comparable sensitivity 
to $j_{\rm d}$ than to the strength of viscosity.
Larger $j_{\rm d}$ with all else equal means weaker effective gravity, and easier unbinding of disk material
for fixed energy input.
We find that the total angular momentum of the disk ($\sim M_{\rm d} j_{\rm d}$) is a sub-dominant parameter compared
to most other inputs.

The asymptotic velocity is controlled primarily by the strength of angular momentum transport, quantified in our simulations by the shear viscosity coefficient $\alpha$, with 
a correlation coefficient $\rho\simeq0.8$. Increasing the rate of
angular momentum transport increases the rate of viscous energy deposition, producing faster outflows. 
The asymptotic velocity is also positively correlated with black hole spin, and to a lesser extent with BH mass, initial entropy, compactness,
and the initial specific angular momentum of the disk. 

The lanthanide fraction has a more distributed dependence on the initial conditions. \citetalias{fernandez2020} found a negative
correlation with increasing disk mass at fixed compactness (also found by \cite{fujibayashi_2020,just_2022}). 
According to Fig.~\ref{fig:spearman_lhd100}, 
the disk mass by itself is not the dominant input
parameter determining $\langle X_{\rm La}\rangle$, however. We therefore looked
for combinations of $C_{\rm d}$, $M_{\rm d}$, and $Y_{\rm e,ini}$ that yielded the strongest correlation, and
found $\sqrt{M_{\rm d}} C_{\rm d} Y_{\rm e,ini}^2$ to be the best. Since this parameter lacks 
a straightforward physical meaning, we found that the product $C_{\rm d} M_{\rm d}$ has the strongest correlation
of a combination of two parameters, which led to our definition of the gravitational energy parameter 
$U_{\rm d}$ (Eq.~\ref{eq:ugrav_disk}). The combination $U_{\rm d} Y_{\rm e,ini}$ is marginally more correlated,
showing that initial neutron richness is not the main determinant, so we adopt $U_{\rm d}$ as the 
dominant input parameter for $\langle X_{\rm La}\rangle$. 

\begin{figure*}[t]
\centering
\includegraphics*[width=\textwidth]{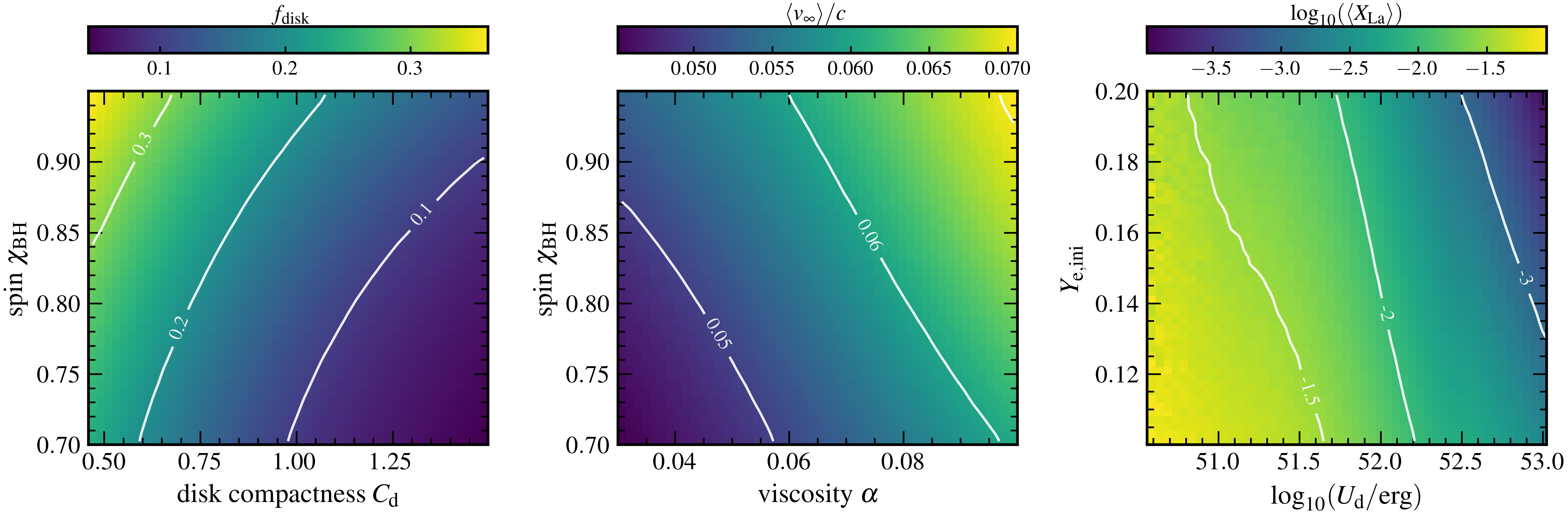}
\caption{Full Dataset emulator predictions for $f_{\rm disk}$ (left), $\langle v_{\infty} \rangle$ (centre), 
and $\langle X_{\rm La}\rangle$ (right), as functions of BH spin and disk compactness for $f_{\rm disk}$, BH spin and viscosity parameter for $\langle v_{\infty} \rangle$ (middle),
and initial electron fraction and  $U_{\rm d}$ for $\langle X_{\rm La}\rangle$.
Values shown are medians within each two-dimensional bin, obtained using 
our dense sampling and marginalizing over all other input parameters.
}
\label{fig:target_heatmap_lhd100}
\end{figure*}

We can understand the dependence on $U_{\rm d}$ as follows. At low disk masses, neutrino emission
dominates, and acts to drive the electron fraction to its equilibrium value given the local entropy. As
the disk mass increases, absorption becomes more important and acts to increase the average $Y_e$ of the
disk. The net $Y_e$ change is set by the competition between
differences in emission and absorption rates, which favors higher $Y_e$ as the disk
mass increases (\citetalias{fernandez2020},\cite{just_2022}). 
Increasing the compactness means higher disk temperatures and overall more neutrino
emission, enhancing this trend. BH spin acts to produce an effect similar to higher compactness (deeper
gravitational potential) with more energy conversion and thus higher neutrino luminosities \cite{fernandez2015}. 
The dependence of $\langle X_{\rm La}\rangle$ on viscosity parameter follows from its strong
correlation with average final $Y_e$ (Fig.~\ref{fig:vel_composition_comparison}), which in turn has a known dependence on viscosity: larger $\alpha$ leads to 
faster expansion of the disk, with faster freezeout of weak interactions, preserving the more neutron-rich
initial conditions (e.g., \cite{metzger2009,fernandez2013,just_2015,fujibayashi_2018}).
The initial specific angular momentum and entropy of the disk have 
a weak influence on $\langle X_{\rm La}\rangle$.

Figure \ref{fig:pred_curve_lhd100} illustrates the dominant  dependence of each output using our dense sampling. 
The trends in the Full Dataset, apparent from 
the middle row of Figure~\ref{fig:3x3_lhd100}, are more clearly delineated. Over the entire input parameter space explored,
the ejected fraction varies over a factor of almost $4$, the asymptotic velocity by $\sim 30\%$, and the lanthanide 
fraction by almost $2$ orders of magnitude.
The percentile intervals around the median indicate the bulk of the variation in outputs due to the other parameters, and does not reach the extreme values seen in Figure~\ref{fig:3x3_lhd100}
(such as an ejected disk fraction of $0.4$, or a lanthanide mass fraction of $10^{-4}$).
Those specific cases occupy favorable combinations of the remaining parameters, and are less likely to be encountered if all input parameters have equal probability.

For comparison, Figure~\ref{fig:pred_curve_lhd100} also shows the results of \citetalias{fernandez2020}, which lie below the median $f_{\rm disk}$ relation obtained here, while following the same overall 
trend with compactness. This offset is consistent with the changes resulting from upgrades to the hydrodynamic setup relative to that used in \citetalias{fernandez2020}, as described in 
Appendix \ref{AppA}. The updated equation of state includes the binding energy of a representative heavy nucleus, providing additional nuclear recombination heating, while the revised neutrino treatment includes additional emission channels. For calibration, we re-simulate two representative models from \citetalias{fernandez2020} with the updated code, which result in increases in $f_{\rm disk}$ of 33\% for the low-compactness calibration model, and 18\% for the high-compactness model. The higher median predicted $f_{\rm disk}$ relative to \citetalias{fernandez2020} is therefore consistent with a quantitative shift introduced by the updated physical treatment, while the underlying trend with compactness remains unchanged. 

The asymptotic velocities from \citetalias{fernandez2020}
also lie on average below the
median range predicted by the emulator, although the limited sampling in viscosity precludes
a more thorough comparison. The calibration runs in Appdendix~\ref{AppA} 
show that while the upgraded code yields more energetic
outflows, the increase in ejected mass is even larger, thus lowering the average velocity by less than $10\%$. 

The lanthanide fractions of \citetalias{fernandez2020} overlap with the predicted range of the emulator, but also extend
to lower values. This is to be expected, in part because the lowest $\langle X_{\rm La}\rangle$ values 
from \citetalias{fernandez2020} are the same 
as those in the Full Dataset (Fig.~\ref{fig:3x3_lhd100}), representing lower-probability regions of parameter space, 
and also because the final entropy distributions obtained with the upgraded code have a systematic shift
to lower values relative to \citetalias{fernandez2020}, which will change $\langle X_{\rm La}\rangle$ for a given
outflow electron fraction distribution (mostly unchanged between code versions).

To assess the distance between the emulator predictions and more realistic high-fidelity models,
we take input parameters from model Q4B5H of \cite{hayashi_2022,hayashi_2023}, which involves
a long-duration GRMHD simulation starting pre-merger, and which results in a disk with a primarily
toroidal field geometry. The input parameters are  
$M_{\rm BH}=6.5M_\odot$ and $M_{\rm d}=0.28M_\odot$. Applying Eq.~\ref{eq:R_d} we obtain $R_{\rm d}=55$\,km.
Using $\alpha=0.03-0.10$, the Dataset 1 emulator predicts $f_{\rm disk}=0.078-0.13$, 
$\langle v_r\rangle/c=0.034-0.059$, and $\langle Y_e\rangle = 0.33-0.35$. Using the Full Dataset
emulator with the same parameters, setting $\chi_{\rm BH}=0.86$, 
and marginalizing over all other inputs, we obtain $f_{\rm disk}=0.092-0.15$, 
$\langle v_r\rangle/c=0.036-0.057$, and $\langle Y_e\rangle = 0.35-0.36$. 
Ref.~\cite{hayashi_2023} reports an ejected fraction $>0.11$, and distributions of post-merger 
ejecta that peak at $Y_{\rm e}\sim 0.25$ and $v_r/c \sim 0.03-0.05$. Our emulator predictions for ejected
fraction and average velocity are consistent with their numbers, as expected
given that \cite{hayashi_2023} find consistence with hydrodynamic results due to 
the toroidal field of the disk. Their electron fraction
distributions are broad, and our predicted averages are different by $\sim 20\%$ from the peak
values. Differences in the neutrino transport scheme can have an important influence here, and
are the likely source of quantitative discrepancies in composition since the disk is massive
and thus optically thick to neutrinos at early times.

For reference,  we also show in Figure \ref{fig:target_heatmap_lhd100} median predictions as a function of combinations of black hole spin, initial electron fraction, and dominant input parameter, using our dense sampling of the Full Dataset input range. The highest ejected fractions are found at low compactness and high spins. Similarly, the fastest outflows are obtained in disks with high-viscosity around BHs with high-spin. The lanthanide fraction shows a weaker dependence on $Y_{\rm e,ini}$ than $U_{\rm d}$, consistent with Fig.~\ref{fig:spearman_lhd100}. 
These smooth two dimensional surfaces demonstrate how the emulator can be used to evaluate parameter dependencies that would be poorly resolved by the original 100 simulations alone.

%-----------------------------------------------
\subsection{Emulator Performance}

A central purpose of developing an emulator is to replace hydrodynamic calculations in applications requiring large numbers of forward-model evaluations. The average computational cost of a single hydrodynamic simulation from our training sets is approximately 
1.5 core-years, or $4.7\times10^7$ core-seconds on the Trillium cluster \cite{scinet_www}. In contrast, evaluating one target with the Full Dataset emulator requires approximately $7\times10^{-5}$\,s per input on a single Trillium compute core. 
Obtaining all three primary ejecta quantities therefore requires approximately $2.1\times10^{-4}$\, core-s, corresponding to an effective acceleration of $\sim 2.2\times10^{11}$ relative to a hydrodynamic simulation. The one-time cost of loading the trained networks is excluded from this comparison, but is on the order of 0.1 core-seconds.

\begin{figure}[t]
\centering
\includegraphics*[width=\columnwidth]{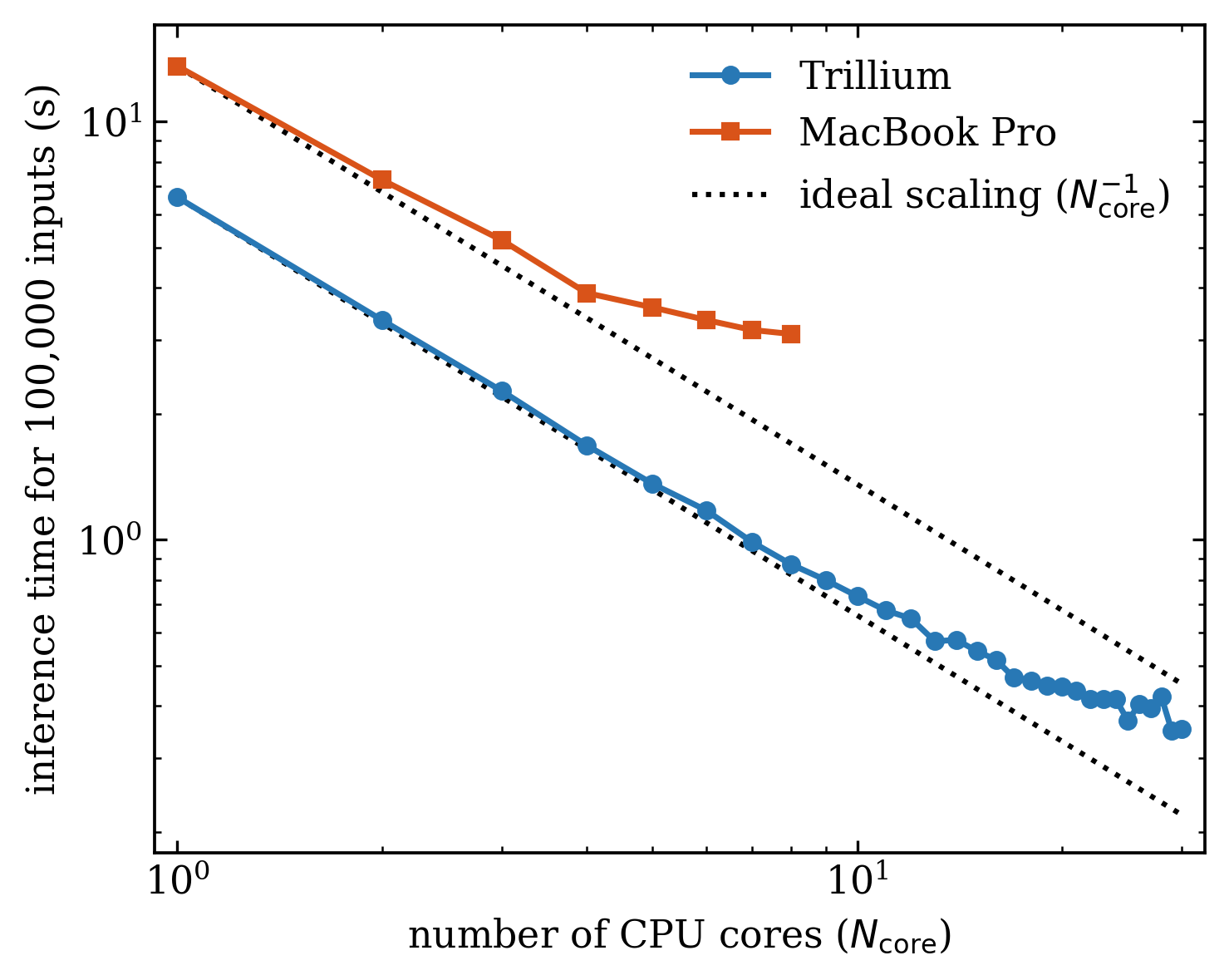}
\caption{Wall-clock time required to evaluate $10^5$ input combinations for one target using the Full Dataset emulator, as a function of the number of CPU cores used for parallel execution. Measurements were performed on the Trillium cluster
 and on a MacBook Pro laptop. The dashed black line shows ideal scaling, anchored independently to the single-core measurement for each system. The timings exclude the one-time cost of loading the trained ensemble. 
}
\label{fig:timing_comp}
\end{figure}

Figure \ref{fig:timing_comp} shows the parallel scaling of inference on
two platforms: the Trillium cluster, with two 96-core AMD EPYC 9655 processors per node, and a 2024 MacBook Pro laptop, with a 
10-core Apple M4 processor comprising four performance and six efficiency cores. For low core count, both computers follow ideal scaling, indicating that the input batch is efficiently distributed. Scaling breaks down for the MacBook when it reaches 4 cores, while the Trillium node has its turn off at $\sim 10$ cores. This turnoff is expected, as process-management and data-transfer overheads become comparable to the time required for the network evaluations themselves. This therefore identifies the most efficient parallel configuration. The earlier turnover on the laptop computer illustrates that this optimal core count (and thus actual emulator-driven speedup of inference workloads) depends on the available hardware.

\begin{figure}[t]
\centering
\includegraphics*[width=\columnwidth]{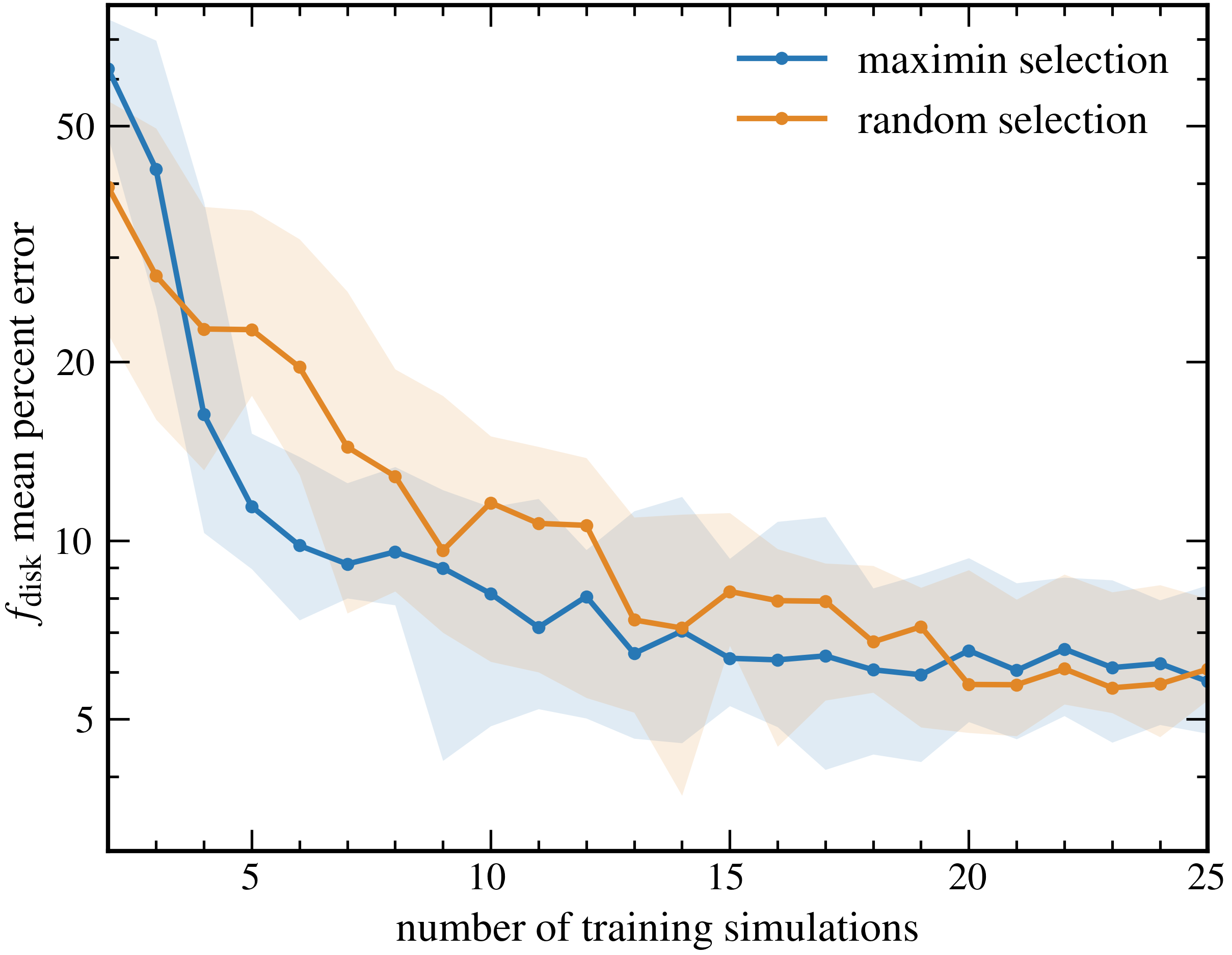}
\caption{
MPE of the emulator-predicted ejected fraction $f_{\rm disk}$ as a function of the number of simulations
in the training set. The training sets are constructed out of simulations from Dataset 1 (3 input parameters), 
using either a maximin selection criterion
(blue) or random selection (orange).
Lines show the median error across ten samplings, and shaded regions enclose the 16th-84th percentile range.
}
\label{fig:mhd_test_log}
\end{figure}

%-----------------------------------------------
\subsection{Higher-fidelity simulations: shrinking the training set \label{sec:reduced_training_set}}

The ability to produce disk outflow simulations that include more physics exists: long-duration GRMHD simulations with
advanced neutrino transport following from dynamic merger conditions have been carried out in recent years (e.g., \cite{hayashi_2022,hayashi_2023,kiuchi2023}).
The cost of these calculations is significantly higher than that of our 2D viscous-hydrodynamic models, however, thus building
a training library of a size comparable to our Full Dataset is out of reach with current computational resources. Nevertheless,
an emulator can in principle be trained on a smaller dataset, so we explore here how predictions worsen as the
dataset size decreases, to guide future work.

Given its smaller size and fewer input parameters, we use Dataset~1 as a baseline, and train
a sequence of emulators that employ nested training sets with increasing number of simulations. We carry out 10 random dataset splits in which five of the 30 simulations are held out, while the remaining 25 simulations are sampled to construct training sets of size $2$ to $25$. We follow two separate strategies: random sampling, and maximin sampling \cite{johnson1990}. 
The latter preferentially adds the point farthest in parameter space from the existing training set. 

Figure \ref{fig:mhd_test_log} shows the MPE of the $f_{\rm disk}$ prediction by the emulators as a function
of training set size.
In the most data-limited regime, the maximin construction substantially improves both the median accuracy and its dispersion. With only six training simulations, it achieves a median error of approximately $10\%$, whereas random selection remains both less accurate and more variable across samplings. The two strategies approach a similar MPE of $\sim 6\%$ once approximately 20 training simulations are included, above which the benefit of additional space-filling optimization becomes comparatively small. Further precision
gains with a larger training set are also slow: using the entirety of Dataset~1 yields an MPE of $4.8\%$ for $f_{\rm disk}$.

Since Dataset~1 fixes $\chi_{\rm BH}$, $s_{\rm ini}$, $Y_{\rm e,ini}$, and ties $R_{\rm d}$ to $M_{\rm BH}$, it excludes several important sources of physical variation, allowing the emulator to achieve greater accuracy than may be expected across a broader GRMHD parameter space. Nevertheless, the result demonstrates that careful space-filling selection can extract useful predictive accuracy from a very small training suite, and provides an initial strategy for adapting our framework to 
substantially more expensive simulations given limited computational resources.

%%%%%%%%%%%%%%%%%%%%%%%%%%%%%%%%%%%%%%%%%%%%%%%%%%%%%%%%%%%%%%%%%%%%%%%
\section{Summary and Discussion\label{sec:discussion}}

We have presented an approach to emulate key quantities that describe the ejecta
produced by BH-NS merger accretion disks, motivated by the need for low-cost forward model
evaluations in multi-messenger parameter inference frameworks. We employ global,
long-duration axisymmetric viscous hydrodynamic simulations of BH tori to 
construct training datasets for emulation, spanning the plausible post-merger conditions
resulting from NS tidal disruption. We use a volume-filling strategy to sample the input parameter
space efficiently, and construct two datasets, one with 30 simulations in terms of 3 input parameters, and 
another dataset with an additional 70 simulations in terms of 7 input parameters 
(Figs.~\ref{fig:full_dataset}-\ref{fig:vel_composition_comparison}, Table~\ref{tab:big_data}).

Using these datasets, we develop one production emulator for the smaller dataset (Dataset 1), and another for the combined dataset (Full Dataset). Emulators are constructed as an ensemble of 50 MLP models (Eq.~\ref{eq:ensemble_mean}) arising from 10 train-validation folds
and 5 initialization seeds per fold, with each input-target mapping treated separately. 
Each emulator predicts the ejected disk fraction $f_{\rm disk}$ (Eq.~\ref{eq:fdisk}), asymptotic velocity $\langle v_\infty\rangle$ (Eq.~\ref{eq:v_inf}), 
average lanthanide fraction $\langle X_{\rm La}\rangle$ from tracer particles, 
mass-weighted radial velocity $\langle v_{\rm r}\rangle$ (Eq.~\ref{eq:v_mean}), 
and mean electron fraction $\langle Y_e\rangle$ (Eq.~\ref{eq:ye_mean})
as a function of the appropriate combination of input parameters (Table~\ref{tab:param_ranges}).

Our main results are the following:
\newline

\noindent
1. -- The Full Dataset emulator reproduces $f_{\rm disk}$, $\langle v_\infty\rangle$, and $\log_{10}\langle X_{\rm La}\rangle$ with out-of-fold MPEs of $5.8\%$, $4.6\%$, and $7.5\%$, respectively (Fig.~\ref{fig:3x3_lhd100}).
Under the same cross-validation partitions, the MLP technique produces the lowest errors among six regression methods tested, with the next best methods having MPEs of $8.1\%$, $5.7\%$, and $10.7\%$ for the
same respective targets (Fig.~\ref{fig:model_comparison}).
The mean radial velocity $\langle v_r\rangle$ and electron fraction $\langle Y_e\rangle$ of the outflow
are predicted with out-of-fold MPEs of $4.9\%$ and $3.1\%$, respectively (Appendix~\ref{AppB}).
The Dataset~1 emulator achieves smaller out-of-fold MPEs (Fig.~\ref{fig:targets_lhd30}), 
however this improvement results from its smoother, lower-dimensional input space rather than from a greater predictive capability. 
\newline

\noindent
2. -- Using the Full Dataset emulator, we densely sample the input parameter domain and identify
the dominant dependencies of the primary target output quantities using Spearman rank correlations (Fig.~\ref{fig:spearman_lhd100}).
The ejected disk fraction is controlled primarily by the disk compactness (Eq.~\ref{eq:compactness}),  
followed by the BH spin, and the product of disk mass and compactness (our gravitational
energy parameter $U_{\rm g}$, Eq.~\ref{eq:ugrav_disk}). 
The initial entropy and electron fraction have a small impact on $f_{\rm disk}$.

The asymptotic velocity is controlled primarily by the viscosity parameter (strength of angular momentum transport), 
followed by BH spin, disk mass, and initial entropy. The disk mass and initial electron fraction
have a small effect on the outflow velocity.

The lanthanide fraction depends on multiple inputs at comparable sensitivity. We found a strong monotonic dependence on the product of disk compactness and disk mass (Eq.~\ref{eq:ugrav_disk}). Additional dependencies include  disk compactness alone, 
initial electron fraction, disk mass alone, and viscosity, with a weak dependence on the initial entropy. Ultimately, the
lanthanide content of the ejecta depends on the
combined density, temperature, and weak interaction histories rather than a single dominant process.

The emulator allows straightforward visualization of the dependence of key outputs on their dominant
input parameters, placing historic results in context (Fig.~\ref{fig:pred_curve_lhd100}), and enabling exploration of 
dependencies on more than one parameter (Fig.~\ref{fig:target_heatmap_lhd100}), which is difficult with simulation results alone,
given the sparseness of the data.
\newline

\noindent
3. --  Evaluation of one scalar target with the Full Dataset emulator requires 
$\sim 7\times10^{-5}\,\mathrm{s}$ on a single core of the Trillium cluster, while obtaining all three primary targets requires $\sim 2.1\times10^{-4}\,\mathrm{s}$. Compared with the approximately 1.5 core-years required for one hydrodynamic simulation on the same cluster, the emulator provides an effective acceleration of $\sim 2.2\times10^{11}$. The emulator is therefore sufficiently fast for applications requiring large numbers of forward model evaluations, including Bayesian parameter inference. 
\newline

\noindent
4. -- Using Dataset~1 as a  baseline to
explore predictive accuracy with a smaller, more expensive training set (e.g., higher fidelity
GRMHD simulations), we train emulators on subsets
of this dataset. We find that maximin selection of the training subset 
provides a substantial improvement over random choice in the most data-limited regime (Fig.~\ref{fig:mhd_test_log}). With only 
six training simulations, maximin selection achieves a median error of approximately $10\%$, and is considerably more stable to changes in the training subset than random selection. The two strategies approach comparable errors once approximately $20$ simulations are included. This result demonstrates that careful space-filling placement on the input parameter space
can extract useful predictive accuracy from a very small number of expensive calculations.
Additional simulations for growing the training set can be targeted toward regions with 
poor local coverage or large out-of-fold residuals, using the maximin criterion or more advanced active learning techniques
(e.g., \cite{ranjan2008,gutmann2016,cranmer2020}).
\newline

The present work is intended as a pathfinder for further development, with the ultimate goal of having
efficient and reliable tools for multi-messenger parameter inference. We can emphasize a few points.
First, the reported mean emulator errors measure how accurately the neural networks reproduce the mapping defined 
by the training simulations, not uncertainties on the underlying physical ejecta. Likewise, 
the ensemble standard deviation (Eq.~\ref{eq:ensemble_dispersion}) quantifies 
disagreement among trained ensemble members rather than a calibrated confidence interval.
Furthermore, the five outputs are emulated independently, allowing the architecture, loss, and target
transformation to be adapted to each, but ignoring correlations among prediction
residuals. This covariance can matter in multi-messenger inference, where the combination of the
outputs determines the kilonova light curve.

Second, the emulator inherits the limits to the physical description of the training simulations, which
include several approximations.
The comparison between results of two versions of the hydrodynamic code (Appendix~\ref{AppA}) illustrates these systematic effects: changes to the equation of state and neutrino treatment modify the ejected disk fraction $f_{\rm disk}$ by $18\%$ and $33\%$ in the two calibration runs, far exceeding the mean interpolation error of the emulator. 
Likewise, previous viscous hydrodynamic studies (e.g., \cite{fernandez2013,fernandez2015}) 
indicate that there is an intrinsic
$\sim 5-10\%$ uncertainty in outputs due to the spatial resolution of the grid. 
In addition, the training datasets
consist of simulations that begin from equilibrium initial conditions rather than a direct post-merger output.
The $3-8\%$ out-of-fold mean errors of the emulator therefore 
appear satisfactory given the magnitude of other systematic uncertainties, and can act
as a benchmark when considering a larger training set to improve interpolation errors.

A number of improvements can be made to our emulation approach. First, the
ensemble dispersion (Fig.~\ref{fig:3x3_lhd100}) indicates that predictive accuracy is worst at the
input domain boundaries. This can be improved by increasing the sampling density at the edges of the domain, 
or increasing the range of the parameters covered beyond physically plausible limits. 
Second, the ensemble prediction (Eq.~\ref{eq:ensemble_mean}) can be turned into a weighted
average, with weights selected according to desired optimization critera (e.g., \cite{goel2007}).
Finally, reduction of the input space dimensionality can be achieved by 
including dominant input features
(e.g., disk compactness instead of $M_{\rm BH}$ and $R_{\rm d}$ separately) 
or other latent variables found with a formal procedure like principal component analysis 
(e.g., \cite{jolliffe2016}).

The evolution of NS-NS mergers is significantly more complex than BH-NS mergers, 
yielding a wider range of remnant configurations and ejecta types
(e.g., \cite{shibata2019,radice2020}). Mapping initial binary parameters to ejecta properties 
is further complicated by uncertainties in the 
finite-temperature nuclear EOS, which governs remnant structure, and unresolved magnetic instabilities 
that regulate hypermassive NS lifetimes (e.g., \cite{kiuchi2025b}).
Parameterizing these physics increases the input space beyond our 7 parameters (Table~\ref{tab:param_ranges}), 
requiring at least the lifetime and radius for non-BH remnants.
A straightforward extension of our emulation framework
at similar precision would demand roughly $10$ additional 
training simulations per new parameter, raising
the required dataset size to at least $90$. However, this requirement can be relaxed in practice: parameters with small dynamic ranges 
can be handled with fewer sample points, theoretical progress may lower the effective dimensionality of
the problem, or a higher emulation error  can be accepted (cf.~Sec.~\ref{sec:reduced_training_set}).

%%%%%%%%%%%%%%%%%%%%%%%%%%%%%%%%%%%%%%%%%%%%%%%%%%%%%%%%%%%%%%%%%%%%%%%
\begin{acknowledgments}
We thank Erik Rosolowsky, Abby Azari, Sharon Morsink, Nicholas Fusco Mushinski, and Ishaq Lee Son for helpful discussions.
This research was supported by the Natural Sciences
and Engineering Research Council (NSERC) of Canada 
through Discovery Grant RGPIN-2022-03463.
JB was also supported by the University of Alberta Physics Graduate Student Travel Award.
The software used in this work
was in part developed by the U.S Department of Energy
(DOE) NNSA-ASC OASCR Flash Center at the University of Chicago. Data visualization was done in part using 
{\tt VisIt} \cite{childs2012}, which is supported by DOE with funding
from the Advanced Simulation and Computing Program
and the Scientific Discovery through Advanced Computing Program. Graphics were developed with {\tt Matplotlib} \cite{hunter2007}.  
This research was enabled in part by computing and storage support provided by 
Compute Ontario \cite{compute-ontario_www} and the Digital
Research Alliance of Canada \cite{alliancecan_www}. 
Computations were performed on the Trillium supercomputer
at the SciNet HPC Consortium \cite{loken2010, ponce2019}. SciNet is
funded by Innovation, Science and Economic Development Canada; the Digital Research Alliance of Canada;
the Ontario Research Fund: Research Excellence; and
the University of Toronto. 
\end{acknowledgments}

%%%%%%%%%%%%%%%%%%%%%%%%%%%%%%%%%%%%%%%%%%%%%%%%%%%%%%%%%%%%%%%%%%%%%%%
\appendix

\begin{table*}  
\centering
\caption{Models from \citetalias{fernandez2020} evolved to calibrate the impact of upgrades in the physics of the hydrodynamic code. Columns from left to right show model name (old: from \citetalias{fernandez2020}, new: recomputed), black hole mass, initial disk mass, radius of initial disk density peak, ejected disk fraction (Eq.~\ref{eq:fdisk}), mass-weighted mean velocity (Eq.~\ref{eq:v_mean}), asymptotic velocity at infinity (Eq.~\ref{eq:v_inf}),
and lanthanide mass fraction of the disk ejecta. All models have initial electron fraction $Y_{\rm e,ini}=0.2$, initial entropy $s_{\rm ini}=8$\,k$_{\rm B}$ per baryon, and use a viscosity parameter $\alpha=0.03$. 
}
\label{tab:appA}
\begin{tabular*} {\textwidth}
{@{\extracolsep{\fill}}lcccccccc}
\hline
Model & $M_{\rm  BH}$ & $M_{\rm d}$ & $R_{\rm d}$ & $f_{\rm disk}$ & $\langle v_{\rm r}\rangle$/c & $\langle v_\infty\rangle$/c & $\log_{10} X_{\rm La}$ & $\langle Y_{\rm e}\rangle$ \\
      & $(M_\odot)$  & $(M_\odot)$ & (km) &  & ($10^{-2}$)  & ($10^{-2}$)  & & \\
\hline
b03d10 (old) & 3 & 0.10 & 50 & 0.18 & 3.5 & 4.3 & -3.1 & 0.29 \\
b03d10 (new) & 3 & 0.10 & 50 & 0.24 & 3.2 & 3.9 & -2.8 & 0.29 \\
\noalign{\smallskip}
b08d03 (old) & 8 & 0.03 & 60 & 0.048 & 3.9 & 4.9 & -2.6 & 0.30\\
b08d03 (new) & 8 & 0.03 & 60 & 0.057 & 3.7 & 4.8 & -2.7 & 0.31\\
\hline
\end{tabular*}
\end{table*}

\section{Impact of code upgrades  \label{AppA}} 

Here we investigate the impact of upgrades in the physics of the hydrodynamic code used for the new simulations reported in this paper, by comparing with results obtained with an earlier version used for the BH-NS disk outflow parameter space survey published in \citetalias{fernandez2020}. 

The {\tt FLASH} disk evolution setup used here includes two important changes. First, the EOS now accounts for a representative heavy nucleus ($^{54}$Mn) in nuclear statistical equilibrium, including its nuclear binding energy contribution to the internal energy \cite{fernandez2024}. This leads to a boost in the outflow velocity relative to the case in which only the nuclear binding energy of alpha particles is included, as in the earlier version of the code. 

Second, the neutrino leakage scheme includes heavy lepton neutrinos in addition to electron-type neutrinos and antineutrinos, as described in \cite{fernandez2022}. While charged-current weak interactions are still used for absorption, the 3-species scheme has additional emission mechanisms: electron-positron pair annihilation, plasmon decay, and nucleon-nucleon bremsstrahlung. This increases the cooling rate relative to the previous version, which only included electron type neutrinos and antineutrinos and charged-current weak interactions. Also, the emitted luminosity is corrected for absorption in the current time step, for use in computing neutrino absorption in the next time step, thus preserving the correct hierarchy of number fluxes \cite{fernandez2022}.

\begin{figure*}
\centering
\includegraphics*[width=\textwidth]{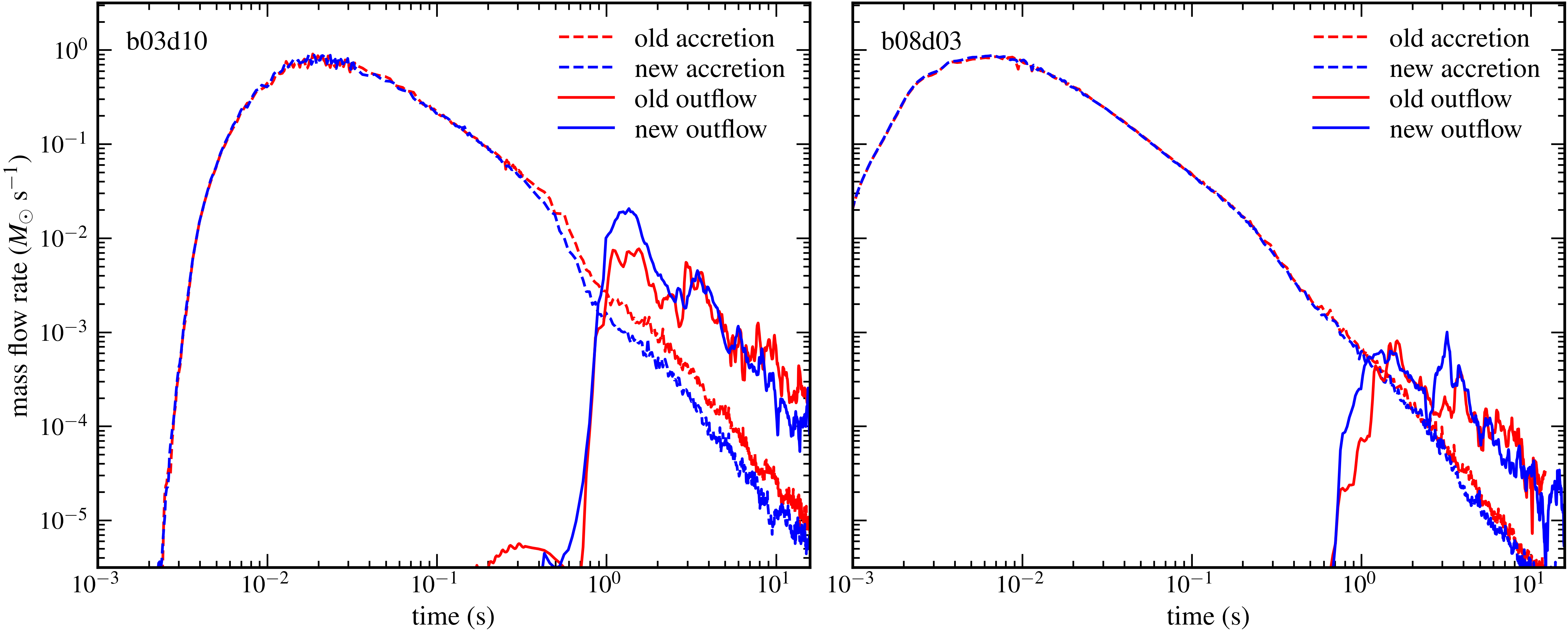}
\caption{Time evolution of the mass accretion rate at the ISCO (dashed lines) and unbound outflow rate at the extraction radius $r_{\rm ext}=10^9$\,cm (solid lines), for the two calibration models b03d10 (left panel) and b08d03 (right panel) described in Table~\ref{tab:appA}. Red lines correspond to results published in \citetalias{fernandez2020}, obtained with a previous version of the code, while blue lines are re-runs with the upgraded version used in this paper. 
}
\label{fig:mt}
\end{figure*}

\begin{figure*}
\centering
\includegraphics[width=\textwidth]{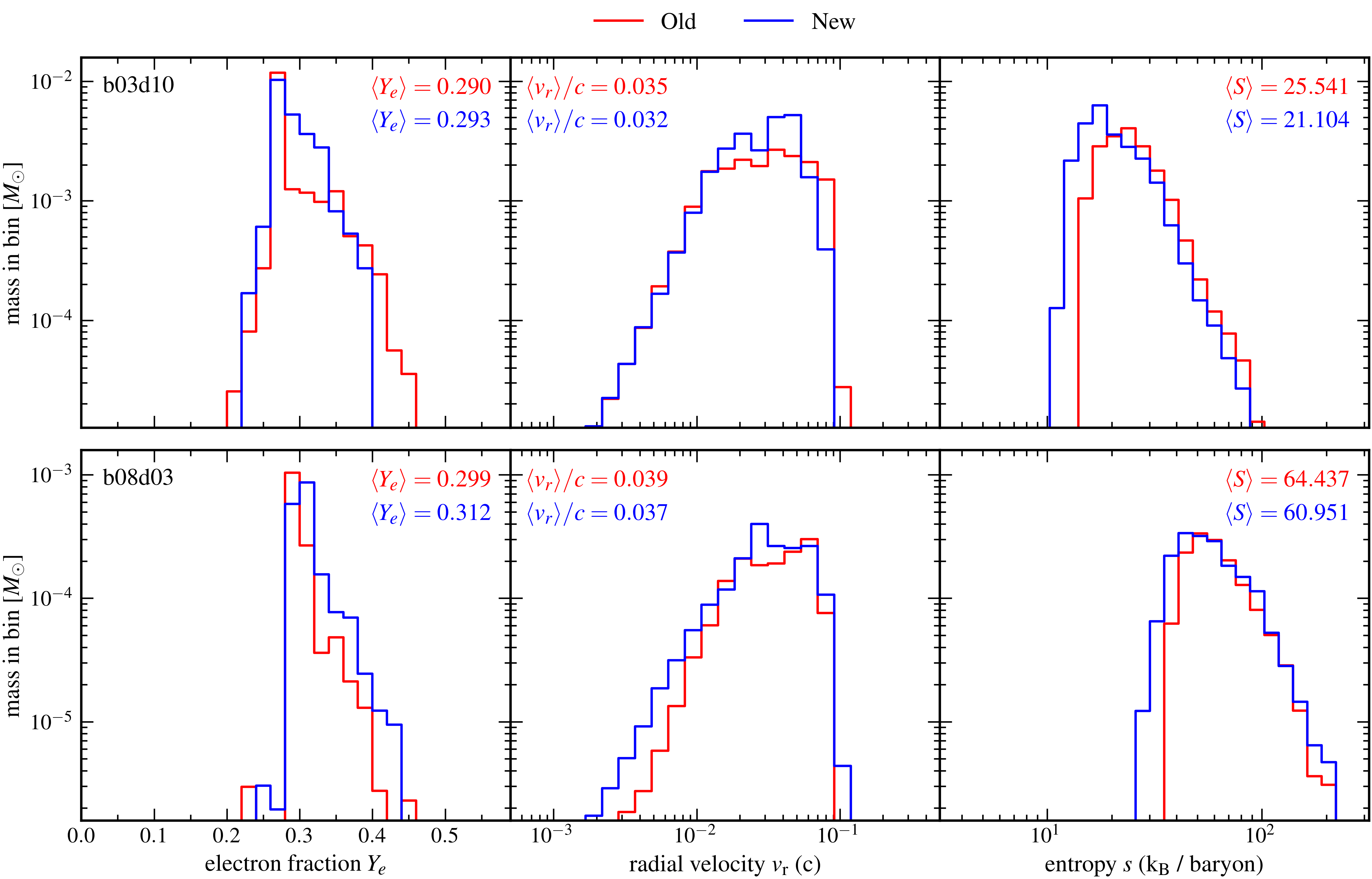}
\caption{Histograms of unbound ejected mass at $r_{\rm ext}$ as a function of electron fraction (left), radial velocity (center), and entropy (right), for the calibration models b03d10 (top) and b08d03 (bottom). Red and blue curves correspond to the previous and current version of the hydrodynamic code, respectively. 
}
\label{fig:2x3}
\end{figure*}

We focus our comparison on two models that sample different disk compactness ($M_{\rm bh}/R_{\rm d}$). This quantity
was found by \citetalias{fernandez2020} to be a key determining factor for the fraction of the disk ejected $f_{\rm disk}$. We take models b03d10 and b08d03 from \citetalias{fernandez2020} (lowest and highest disk compactness, respectively), and evolve them again with the current version of the code using the same spatial resolution, boundary conditions, and initial conditions. For consistency with \citetalias{fernandez2020}, we analyze data up to $5,000$ orbits at $r=R_{\rm d}$ instead of the $7,000$ orbits used in our training datasets (Sec.~\ref{sec:training_dataset}). Model parameters are shown in Table~\ref{tab:appA}.

Figure \ref{fig:mt} compares the time evolution of the mass accretion rate onto the black hole and the 
total mass outflow rate for both models and code versions. 
The upgraded code results in a stronger mass outflow rate, for both models, along with a stronger decrease in the mass accretion rate when the disk transitions from the neutrino-cooled into the radiatively-inefficient stage at $\sim 0.3$\,s. This is expected given the enhanced nuclear energy release provided by the representative heavy nucleus $^{54}$Mn, which provides an additional velocity boost to the ejecta relative to inclusion of only $\alpha$ particle recombination \cite{fernandez2024}. The difference between code versions is less pronounced in the more compact model b08d03, as a larger fraction of the disk mass is accreted before the outflow is launched, which moderates the impact of the extra energy deposition. 
As shown in Table~\ref{tab:appA}, the fraction of the disk ejected in the low compactness model increases by $33\%$ with the updated code ($0.18$ to $0.24$), whereas in the high compactness model this boost is $18\%$ ($0.048$ to $0.057$).

Figure \ref{fig:2x3} shows histograms of unbound ejected mass as a function of electron fraction $Y_e$, radial velocity $v_{\rm r}$, and entropy $s$. These histograms are constructed by binning the unbound mass outflow rate at $r_{\rm ext}$ as a function
of the three variables, and time-integrating the result for each bin.
The $Y_e$ histograms show an overall similar shape in width and height, with a systematic shift to higher $Y_e$ in the updated code. The mean $Y_e$ of the ejecta is $1\%$ and $4\%$ higher for the low and high-compactness models, respectively.

The radial velocity distributions are also very similar in the slope of their low velocity tail and the position
of the high-velocity cutoff. While the upgraded code results in unbound ejecta that is more energetic by $\sim 10\%$
in both models, the increase in ejecta mass is larger, thus both the mean and asymptotic velocities are lower
with the updated code.

The entropy distributions show similar levels of agreements as $Y_e$ and velocity, now with a systematic shift to 
lower average entropy in both models. The histograms indicate that the upgraded code extends the
distribution on the low entropy side, even shifting the peak.

The results of this comparison show that both versions of the code yield largely consistent results, which differ
at the quantitative level. Table~\ref{tab:appA} shows that out of the three key quantities we emulate, only the
ejected disk fraction shows significant changes $>10\%$ (beyond those expected from other factors such as spatial 
resolution) when using the upgraded code.

\begin{figure*}[t]
\centering
\includegraphics*[width=0.7\textwidth]{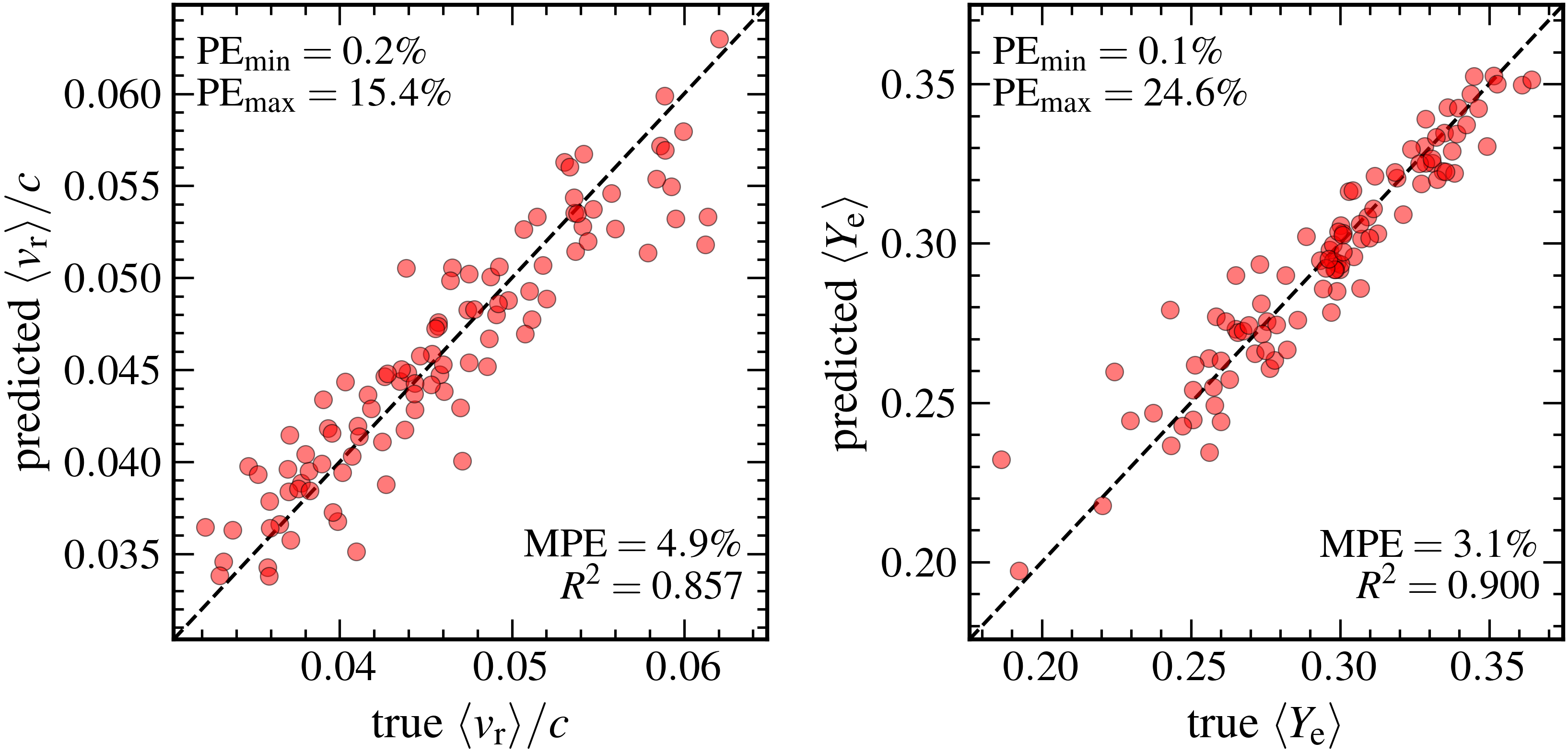}
\caption{Out-of-fold predictions of the Full Dataset emulator for the secondary targets $\langle v_{\rm r}\rangle$ (left) and $\langle Y_{\rm e}\rangle$ (right).
}
\label{fig:secondary_targets_lhd100}
\end{figure*}

\begin{figure*}[t]
\centering
\includegraphics*[width=\textwidth]{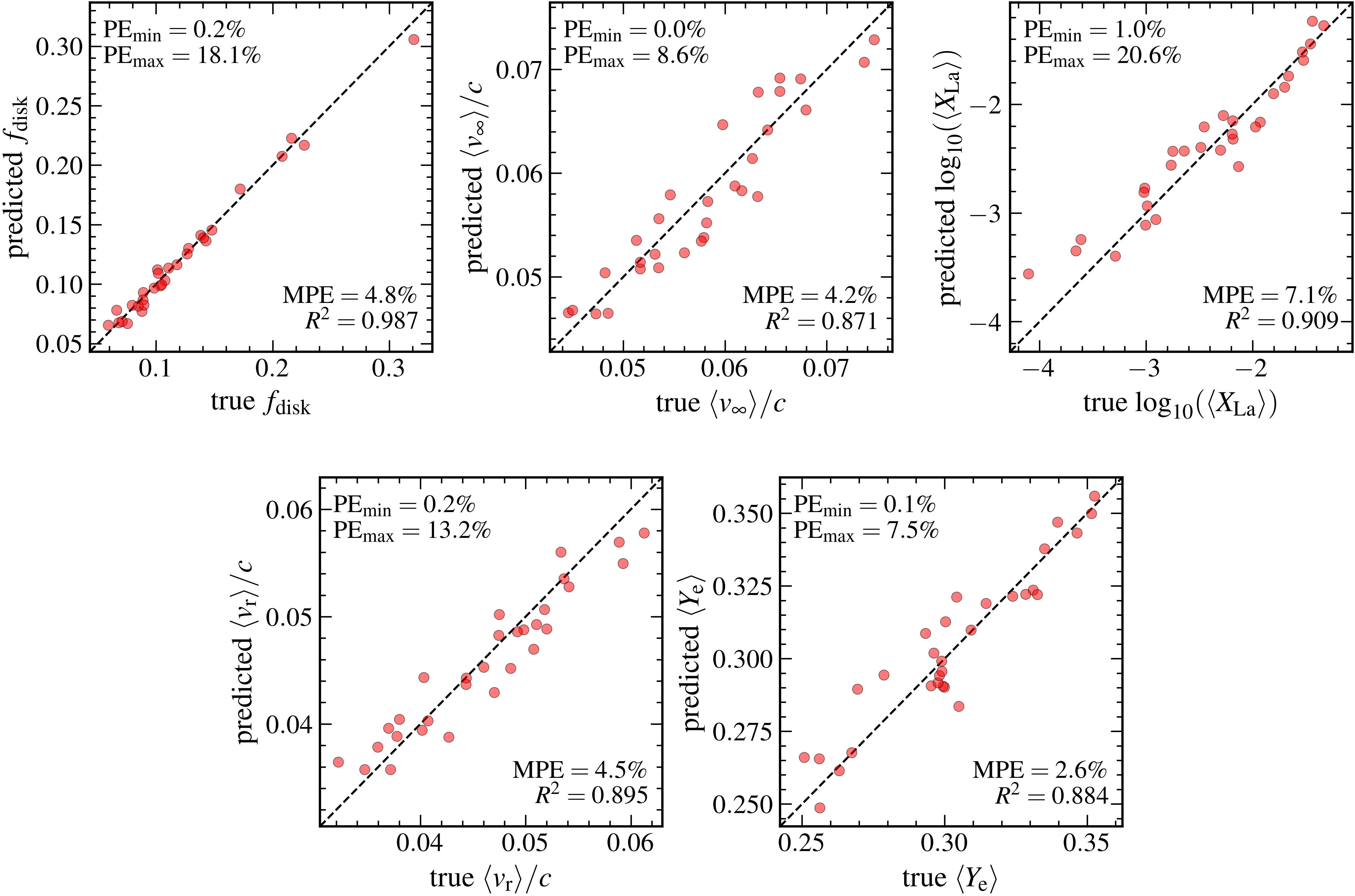}
\caption{Out-of-fold predictions of the Dataset~1 emulator for the three primary targets, $f_{\rm disk}$, $\langle v_\infty\rangle$, and $\log_{10}X_{\rm La}$, and the two secondary targets, $\langle v_{\rm r}\rangle$ and $\langle Y_{\rm e}\rangle$.}
\label{fig:targets_lhd30}
\end{figure*}

%%%%%%%%%%%%%%%%%%%%%%%%%%%%%%%%%%%%%%%%%%%%%%%%%%%%%%%%%%%%%%%%%%%%%%%
\section{Secondary Emulation Targets and Dataset 1 Emulator}\label{AppB} 

In addition to the three primary targets discussed in Section~\ref{sec:results}, we emulate the mass-weighted mean radial velocity at the end of the simulation $\langle v_{\rm r}\rangle$ (Eq.~\ref{eq:v_mean}), and the mass-weighted
mean electron fraction at the end of the simulation $\langle Y_{\rm e}\rangle$ (Eq.~\ref{eq:ye_mean}). These quantities are included because they are common diagnostics of disk outflow simulations, and are frequently adopted as inputs to surrogate kilonova models. The neural network hyperparameters employed are listed in Table~\ref{tab:hyperparameters}.

Figure~\ref{fig:secondary_targets_lhd100} compares the out-of-fold predictions of the Full Dataset emulator with the simulation values. The radial velocity is closely related to the asymptotic velocity used in the primary analysis, although $\langle v_{\rm r}\rangle$ measures the velocity at the extraction radius rather than the velocity obtained after converting the remaining ejecta energy into kinetic energy. The MPE for $\langle v_{\rm r}\rangle$ is $4.9\%$, very close to that of $\langle v_\infty\rangle$ 
($4.6\%$), which
we attribute to both quantities being tightly correlated with each other (Fig.~\ref{fig:vel_composition_comparison}).
Similarly, $\langle Y_{\rm e}\rangle$ is related to the average lanthanide mass fraction, but the relation is not one-to-one because the final nucleosynthetic composition also depends on the entropy and expansion history of the ejecta. 
Notably, the MPE of $\langle Y_{\rm e}\rangle$ is $3.1\%$, significantly lower than all other targets in the Full Dataset
emulator. This stands in contrast to $\langle X_{\rm La}\rangle$, which has an MPE of $7.5\%$ (Fig.~\ref{fig:3x3_lhd100}).
Emulating these quantities independently therefore avoids imposing any approximate conversion between related but physically distinct outputs.

For completeness, Figure~\ref{fig:targets_lhd30} presents the out-of-fold predictions for all five targets using the Dataset~1 emulator. These results provide the corresponding validation for the reduced parameter space in which $\chi_{\rm BH}$, $s_{\rm ini}$, and $Y_{{\rm e},{\rm ini}}$ are fixed, and $R_{\rm d}$ is determined by $M_{\rm BH}$, with no imposed variation. As in the analysis presented in Sec.~\ref{sec:validation}, all predictions shown here are obtained for simulations excluded from the corresponding training fold. The MPEs of all
targets are lower than the corresponding MPEs obtained with the Full Dataset emulator 
(Figs.~\ref{fig:3x3_lhd100} and \ref{fig:secondary_targets_lhd100}). The lower overall values are expected given
the reduced dimensionality of this training set, which contains fewer non-linear dependencies. The relative hierarchy
of MPEs is the same as the Full Dataset: $\langle X_{\rm La}\rangle$ 
is the hardest quantity to predict, followed by $f_{\rm disk}$, 
then the two velocities, which have similar predictive accuracy. The outflow electron fraction remains 
the most accurately predicted target. 

%%%%%%%%%%%%%%%%%%%%%%%%%%%%%%%%%%%%%%%%%%%%%%%%%%%%%%%%%%%%%%%%%%%%%%%

\section{Training Dataset Input Parameters and Scalar Outputs}  \label{AppC}

The initial parameters and output diagnostics for each simulation in the training datasets are provided in Table~\ref{tab:big_data}. The first 30 entries correspond to Dataset~1, while the remaining 70 simulations complete the Full Dataset.

\begin{table*} [p]
\centering
\begingroup
\scriptsize
\setlength{\tabcolsep}{3.0pt}
\renewcommand{\arraystretch}{1.05}
\caption{Initial conditions and final ejecta properties for the 100 simulations forming the Full Dataset. The first
30 rows correspond to Dataset 1, and the remaining 70 rows to Dataset 2. Numbers are given to three significant
digits, for consistency. Deviations from exact values in Table~\ref{tab:param_ranges} (e.g., entropy in Dataset 1) 
arise from floating point tolerances, and indicate the precision to which inputs are chosen.}
\label{tab:big_data}
\begin{ruledtabular}
\begin{tabular}{cccccccccccc}
$M_{\rm BH}$ & $M_{\rm d}$ & $R_{\rm d}$ & $\alpha$ & $\chi_{\rm BH}$ & $s_{\rm ini}$ & $Y_{{\rm e},{\rm ini}}$ & $f_{\rm disk}$ & $\langle v_{\rm r}\rangle/c$ & $\langle v_\infty\rangle/c$ & $\log_{10}X_{\rm La}$ & $\langle Y_{\rm e}\rangle$ \\
$(M_\odot)$ & $(M_\odot)$ & $(\mathrm{km})$ & & & $(k_{\rm B}\,\mathrm{baryon}^{-1})$ & & & $(10^{-2})$ & $(10^{-2})$ & & \\
\hline
$2.78$ & $0.0257$ & $50.0$ & $0.0942$ & $0.800$ & $8.00$ & $0.150$ & $0.321$ & $5.93$ & $6.79$ & $-1.52$ & $0.267$ \\
$3.29$ & $0.152$ & $50.0$ & $0.0373$ & $0.800$ & $8.00$ & $0.150$ & $0.216$ & $3.59$ & $4.50$ & $-2.30$ & $0.293$ \\
$3.61$ & $0.0637$ & $50.0$ & $0.0404$ & $0.800$ & $8.00$ & $0.150$ & $0.208$ & $3.78$ & $4.73$ & $-2.49$ & $0.298$ \\
$3.78$ & $0.120$ & $50.0$ & $0.0706$ & $0.800$ & $7.99$ & $0.150$ & $0.227$ & $4.74$ & $5.35$ & $-1.97$ & $0.300$ \\
$4.36$ & $0.0380$ & $50.0$ & $0.0591$ & $0.800$ & $8.00$ & $0.150$ & $0.172$ & $4.44$ & $5.31$ & $-2.46$ & $0.298$ \\
$4.97$ & $0.0530$ & $50.0$ & $0.0610$ & $0.800$ & $8.00$ & $0.150$ & $0.148$ & $4.86$ & $5.77$ & $-2.64$ & $0.309$ \\
$5.06$ & $0.0235$ & $50.2$ & $0.0569$ & $0.800$ & $8.00$ & $0.150$ & $0.141$ & $4.43$ & $5.60$ & $-2.28$ & $0.299$ \\
$5.43$ & $0.0296$ & $51.4$ & $0.0726$ & $0.800$ & $8.01$ & $0.150$ & $0.138$ & $5.20$ & $6.17$ & $-2.19$ & $0.296$ \\
$5.91$ & $0.0816$ & $53.0$ & $0.0749$ & $0.800$ & $8.01$ & $0.150$ & $0.127$ & $5.10$ & $6.10$ & $-2.77$ & $0.333$ \\
$6.29$ & $0.122$ & $54.3$ & $0.0339$ & $0.800$ & $8.00$ & $0.150$ & $0.0661$ & $3.22$ & $4.46$ & $-3.66$ & $0.324$ \\
$6.83$ & $0.0211$ & $56.1$ & $0.0317$ & $0.800$ & $8.01$ & $0.150$ & $0.0708$ & $3.72$ & $4.85$ & $-2.75$ & $0.300$ \\
$7.38$ & $0.0581$ & $57.9$ & $0.0369$ & $0.800$ & $8.00$ & $0.150$ & $0.0654$ & $3.98$ & $5.17$ & $-3.59$ & $0.315$ \\
$7.68$ & $0.192$ & $58.9$ & $0.0682$ & $0.800$ & $8.01$ & $0.150$ & $0.0895$ & $5.08$ & $6.32$ & $-3.01$ & $0.340$ \\
$8.11$ & $0.0146$ & $61.7$ & $0.0437$ & $0.800$ & $8.00$ & $0.150$ & $0.0590$ & $3.47$ & $4.82$ & $-1.93$ & $0.279$ \\
$8.41$ & $0.0929$ & $66.1$ & $0.0552$ & $0.800$ & $7.99$ & $0.150$ & $0.0877$ & $4.70$ & $5.79$ & $-2.91$ & $0.331$ \\
$9.00$ & $0.0324$ & $75.0$ & $0.0483$ & $0.800$ & $8.01$ & $0.150$ & $0.0847$ & $4.07$ & $5.17$ & $-2.18$ & $0.295$ \\
$9.17$ & $0.0400$ & $77.6$ & $0.0642$ & $0.800$ & $8.00$ & $0.150$ & $0.103$ & $4.60$ & $5.83$ & $-2.19$ & $0.299$ \\
$9.93$ & $0.0177$ & $88.9$ & $0.0459$ & $0.800$ & $8.01$ & $0.150$ & $0.0890$ & $3.70$ & $5.17$ & $-1.80$ & $0.269$ \\
$10.1$ & $0.0133$ & $90.6$ & $0.0974$ & $0.800$ & $8.01$ & $0.150$ & $0.143$ & $5.34$ & $6.54$ & $-1.53$ & $0.256$ \\
$10.5$ & $0.230$ & $93.1$ & $0.0793$ & $0.800$ & $8.00$ & $0.150$ & $0.111$ & $4.98$ & $6.27$ & $-3.01$ & $0.346$ \\
$11.2$ & $0.0483$ & $97.0$ & $0.0984$ & $0.800$ & $8.00$ & $0.150$ & $0.136$ & $5.79$ & $7.05$ & $-1.76$ & $0.305$ \\
$11.3$ & $0.187$ & $97.6$ & $0.0817$ & $0.800$ & $7.99$ & $0.150$ & $0.102$ & $4.75$ & $6.42$ & $-3.02$ & $0.335$ \\
$11.8$ & $0.149$ & $101$ & $0.0508$ & $0.800$ & $8.00$ & $0.150$ & $0.0795$ & $3.80$ & $5.13$ & $-3.61$ & $0.328$ \\
$12.2$ & $0.0158$ & $103$ & $0.0899$ & $0.800$ & $8.01$ & $0.150$ & $0.118$ & $5.41$ & $6.54$ & $-1.46$ & $0.263$ \\
$12.6$ & $0.267$ & $106$ & $0.0650$ & $0.800$ & $8.00$ & $0.150$ & $0.0886$ & $4.03$ & $5.46$ & $-3.29$ & $0.352$ \\
$13.3$ & $0.0125$ & $110$ & $0.0909$ & $0.800$ & $8.01$ & $0.150$ & $0.101$ & $5.36$ & $6.74$ & $-1.33$ & $0.251$ \\
$13.7$ & $0.107$ & $112$ & $0.0871$ & $0.800$ & $7.99$ & $0.150$ & $0.107$ & $6.12$ & $7.47$ & $-2.13$ & $0.304$ \\
$13.9$ & $0.0101$ & $113$ & $0.0778$ & $0.800$ & $8.01$ & $0.150$ & $0.0982$ & $4.92$ & $5.98$ & $-1.44$ & $0.256$ \\
$14.5$ & $0.287$ & $117$ & $0.0511$ & $0.800$ & $8.00$ & $0.150$ & $0.0679$ & $4.02$ & $5.82$ & $-4.10$ & $0.353$ \\
$14.7$ & $0.0702$ & $118$ & $0.0857$ & $0.800$ & $8.01$ & $0.150$ & $0.105$ & $5.18$ & $6.32$ & $-1.70$ & $0.299$ \\
\hline\hline
$2.50$ & $0.0112$ & $54.4$ & $0.0635$ & $0.790$ & $8.49$ & $0.147$ & $0.362$ & $4.87$ & $5.80$ & $-1.42$ & $0.258$ \\
$2.69$ & $0.0362$ & $52.6$ & $0.0573$ & $0.892$ & $6.61$ & $0.118$ & $0.368$ & $4.40$ & $5.00$ & $-1.70$ & $0.274$ \\
$3.01$ & $0.234$ & $51.7$ & $0.0661$ & $0.736$ & $6.78$ & $0.185$ & $0.261$ & $4.61$ & $5.09$ & $-1.95$ & $0.282$ \\
$3.15$ & $0.0611$ & $55.4$ & $0.0675$ & $0.939$ & $8.35$ & $0.103$ & $0.402$ & $5.15$ & $5.60$ & $-1.74$ & $0.289$ \\
$3.25$ & $0.00397$ & $45.2$ & $0.0819$ & $0.805$ & $6.10$ & $0.162$ & $0.217$ & $4.47$ & $5.21$ & $-1.47$ & $0.243$ \\
$3.56$ & $0.0152$ & $55.9$ & $0.0985$ & $0.860$ & $7.25$ & $0.193$ & $0.291$ & $5.07$ & $6.07$ & $-1.90$ & $0.278$ \\
$3.61$ & $0.0253$ & $56.4$ & $0.0327$ & $0.728$ & $6.70$ & $0.137$ & $0.195$ & $3.59$ & $4.49$ & $-1.79$ & $0.275$ \\
$3.90$ & $0.00300$ & $46.9$ & $0.0560$ & $0.852$ & $8.18$ & $0.172$ & $0.234$ & $4.28$ & $5.15$ & $-1.61$ & $0.265$ \\
$4.07$ & $0.0958$ & $55.8$ & $0.0345$ & $0.825$ & $8.88$ & $0.182$ & $0.211$ & $3.70$ & $4.52$ & $-2.86$ & $0.310$ \\
$4.28$ & $0.154$ & $43.1$ & $0.0448$ & $0.753$ & $7.18$ & $0.116$ & $0.115$ & $3.83$ & $4.68$ & $-2.49$ & $0.307$ \\
$4.44$ & $0.00862$ & $51.8$ & $0.0852$ & $0.889$ & $8.56$ & $0.144$ & $0.259$ & $6.00$ & $6.91$ & $-1.71$ & $0.294$ \\
$4.59$ & $0.0757$ & $55.6$ & $0.0627$ & $0.950$ & $6.95$ & $0.171$ & $0.270$ & $4.36$ & $5.09$ & $-3.66$ & $0.327$ \\
$4.68$ & $0.0222$ & $45.0$ & $0.0949$ & $0.739$ & $7.98$ & $0.128$ & $0.140$ & $5.47$ & $6.18$ & $-1.80$ & $0.282$ \\
$4.99$ & $0.300$ & $53.0$ & $0.0755$ & $0.839$ & $7.60$ & $0.170$ & $0.201$ & $5.12$ & $5.70$ & $-1.77$ & $0.338$ \\
$5.04$ & $0.00523$ & $44.1$ & $0.0406$ & $0.775$ & $8.46$ & $0.138$ & $0.0925$ & $3.82$ & $4.56$ & $-1.64$ & $0.262$ \\
$5.35$ & $0.0407$ & $57.2$ & $0.0882$ & $0.721$ & $6.67$ & $0.153$ & $0.135$ & $4.78$ & $5.79$ & $-1.73$ & $0.275$ \\
$5.38$ & $0.200$ & $55.8$ & $0.0504$ & $0.904$ & $7.88$ & $0.153$ & $0.198$ & $4.18$ & $5.12$ & $-2.95$ & $0.329$ \\
$5.63$ & $0.00558$ & $48.3$ & $0.0788$ & $0.869$ & $7.83$ & $0.112$ & $0.155$ & $5.58$ & $6.71$ & $-1.62$ & $0.265$ \\
$5.82$ & $0.00706$ & $52.1$ & $0.0389$ & $0.742$ & $7.09$ & $0.194$ & $0.0671$ & $3.30$ & $4.44$ & $-1.78$ & $0.259$ \\
$6.06$ & $0.174$ & $49.8$ & $0.0909$ & $0.810$ & $8.67$ & $0.131$ & $0.136$ & $5.86$ & $6.61$ & $-2.23$ & $0.344$ \\
\end{tabular}
\end{ruledtabular}
\endgroup
\end{table*}

\begin{table*}[p]
\centering
\begingroup
\scriptsize
\setlength{\tabcolsep}{3.0pt}
\renewcommand{\arraystretch}{1.05}
\textsc{Table~\ref{tab:big_data} (continued)}\par\medskip
\begin{ruledtabular}
\begin{tabular}{cccccccccccc}
$M_{\rm BH}$ & $M_{\rm d}$ & $R_{\rm d}$ & $\alpha$ & $\chi_{\rm BH}$ & $s_{\rm ini}$ & $Y_{{\rm e},{\rm ini}}$ & $f_{\rm disk}$ & $\langle v_{\rm r}\rangle/c$ & $\langle v_\infty\rangle/c$ & $\log_{10}X_{\rm La}$ & $\langle Y_{\rm e}\rangle$ \\
$(M_\odot)$ & $(M_\odot)$ & $(\mathrm{km})$ & & & $(k_{\rm B}\,\mathrm{baryon}^{-1})$ & & & $(10^{-2})$ & $(10^{-2})$ & & \\
\hline
$6.24$ & $0.0195$ & $55.8$ & $0.0512$ & $0.830$ & $6.42$ & $0.106$ & $0.121$ & $4.38$ & $5.43$ & $-1.70$ & $0.276$\\
$6.40$ & $0.0133$ & $52.8$ & $0.0351$ & $0.937$ & $7.64$ & $0.124$ & $0.172$ & $4.44$ & $5.54$ & $-2.47$ & $0.321$\\
$6.60$ & $0.0452$ & $53.0$ & $0.0705$ & $0.843$ & $8.87$ & $0.155$ & $0.121$ & $5.38$ & $6.50$ & $-2.58$ & $0.327$\\
$6.75$ & $0.0831$ & $53.2$ & $0.0423$ & $0.849$ & $7.45$ & $0.102$ & $0.0940$ & $4.25$ & $5.32$ & $-2.77$ & $0.329$\\
$6.95$ & $0.0310$ & $60.0$ & $0.0932$ & $0.935$ & $8.77$ & $0.168$ & $0.204$ & $6.21$ & $7.70$ & $-2.63$ & $0.336$\\
$7.06$ & $0.00804$ & $57.2$ & $0.0726$ & $0.706$ & $7.08$ & $0.111$ & $0.0750$ & $4.16$ & $4.96$ & $-1.30$ & $0.220$\\
$7.25$ & $0.0425$ & $48.3$ & $0.0300$ & $0.769$ & $8.08$ & $0.158$ & $0.0280$ & $3.32$ & $4.49$ & $-3.20$ & $0.310$\\
$7.47$ & $0.0108$ & $68.3$ & $0.0645$ & $0.801$ & $6.54$ & $0.122$ & $0.131$ & $4.35$ & $5.34$ & $-1.37$ & $0.237$\\
$7.60$ & $0.00465$ & $64.0$ & $0.0916$ & $0.920$ & $7.61$ & $0.186$ & $0.197$ & $5.42$ & $6.41$ & $-1.70$ & $0.301$\\
$7.78$ & $0.0660$ & $54.8$ & $0.0779$ & $0.759$ & $6.83$ & $0.199$ & $0.0600$ & $4.53$ & $5.50$ & $-2.79$ & $0.300$\\
$7.95$ & $0.0865$ & $60.8$ & $0.100$ & $0.775$ & $7.28$ & $0.140$ & $0.0925$ & $5.36$ & $6.24$ & $-2.40$ & $0.303$\\
$8.06$ & $0.185$ & $57.6$ & $0.0466$ & $0.915$ & $7.56$ & $0.178$ & $0.104$ & $3.93$ & $5.13$ & $-4.02$ & $0.361$\\
$8.34$ & $0.107$ & $73.6$ & $0.0822$ & $0.700$ & $7.50$ & $0.165$ & $0.0846$ & $4.56$ & $5.82$ & $-2.55$ & $0.298$\\
$8.43$ & $0.00626$ & $64.5$ & $0.0483$ & $0.903$ & $7.36$ & $0.135$ & $0.127$ & $4.58$ & $5.73$ & $-1.63$ & $0.273$\\
$8.74$ & $0.0170$ & $60.3$ & $0.0716$ & $0.875$ & $8.20$ & $0.196$ & $0.100$ & $5.37$ & $6.59$ & $-2.62$ & $0.313$\\
$8.88$ & $0.263$ & $71.4$ & $0.0861$ & $0.857$ & $6.90$ & $0.113$ & $0.112$ & $4.39$ & $5.45$ & $-2.27$ & $0.345$\\
$9.06$ & $0.00490$ & $79.8$ & $0.0499$ & $0.766$ & $6.44$ & $0.173$ & $0.0857$ & $3.38$ & $4.78$ & $-1.43$ & $0.251$\\
$9.15$ & $0.127$ & $74.0$ & $0.0599$ & $0.762$ & $9.00$ & $0.123$ & $0.0862$ & $4.54$ & $5.62$ & $-2.53$ & $0.331$\\
$9.30$ & $0.0513$ & $83.4$ & $0.0395$ & $0.884$ & $8.29$ & $0.200$ & $0.144$ & $4.71$ & $5.92$ & $-3.11$ & $0.339$\\
$9.53$ & $0.0213$ & $83.3$ & $0.0417$ & $0.845$ & $6.75$ & $0.146$ & $0.0862$ & $3.76$ & $5.24$ & $-1.90$ & $0.297$\\
$9.81$ & $0.0722$ & $75.5$ & $0.0736$ & $0.714$ & $8.25$ & $0.133$ & $0.0669$ & $4.75$ & $5.65$ & $-2.05$ & $0.301$\\
$9.96$ & $0.00437$ & $104$ & $0.0836$ & $0.819$ & $7.40$ & $0.159$ & $0.174$ & $4.64$ & $6.08$ & $-1.17$ & $0.230$\\
$10.1$ & $0.204$ & $99.7$ & $0.0745$ & $0.908$ & $8.15$ & $0.109$ & $0.187$ & $4.93$ & $6.43$ & $-2.42$ & $0.349$\\
$10.3$ & $0.00608$ & $106$ & $0.0894$ & $0.783$ & $6.88$ & $0.100$ & $0.170$ & $4.65$ & $5.58$ & $-1.23$ & $0.192$\\
$10.5$ & $0.0162$ & $99.4$ & $0.0454$ & $0.708$ & $8.38$ & $0.167$ & $0.0797$ & $3.60$ & $4.75$ & $-1.76$ & $0.257$\\
$10.6$ & $0.0382$ & $104$ & $0.0586$ & $0.799$ & $7.46$ & $0.180$ & $0.101$ & $4.10$ & $5.47$ & $-2.28$ & $0.298$\\
$10.9$ & $0.0120$ & $106$ & $0.0769$ & $0.899$ & $7.16$ & $0.140$ & $0.207$ & $5.79$ & $6.91$ & $-1.56$ & $0.272$\\
$11.0$ & $0.113$ & $103$ & $0.0978$ & $0.924$ & $6.71$ & $0.150$ & $0.200$ & $5.84$ & $7.37$ & $-2.70$ & $0.342$\\
$11.1$ & $0.00960$ & $94.0$ & $0.0316$ & $0.931$ & $6.49$ & $0.189$ & $0.124$ & $3.99$ & $5.81$ & $-1.85$ & $0.336$\\
$11.3$ & $0.00364$ & $89.2$ & $0.0523$ & $0.723$ & $8.79$ & $0.108$ & $0.0489$ & $3.53$ & $4.71$ & $-1.06$ & $0.186$\\
$11.5$ & $0.0685$ & $83.6$ & $0.0619$ & $0.794$ & $7.89$ & $0.191$ & $0.0621$ & $3.90$ & $5.10$ & $-3.07$ & $0.311$\\
$11.7$ & $0.00681$ & $91.1$ & $0.0955$ & $0.834$ & $8.02$ & $0.179$ & $0.115$ & $5.31$ & $6.84$ & $-1.37$ & $0.266$\\
$11.9$ & $0.270$ & $98.8$ & $0.0365$ & $0.868$ & $8.66$ & $0.156$ & $0.0986$ & $3.90$ & $5.49$ & $-3.20$ & $0.364$\\
$12.0$ & $0.102$ & $96.0$ & $0.0604$ & $0.893$ & $6.63$ & $0.142$ & $0.113$ & $4.26$ & $5.65$ & $-2.86$ & $0.332$\\
$12.2$ & $0.0294$ & $112$ & $0.0966$ & $0.746$ & $7.78$ & $0.115$ & $0.130$ & $5.60$ & $6.95$ & $-1.51$ & $0.251$\\
$12.5$ & $0.0543$ & $112$ & $0.0929$ & $0.879$ & $6.37$ & $0.127$ & $0.173$ & $6.14$ & $7.54$ & $-1.84$ & $0.307$\\
$12.7$ & $0.0140$ & $112$ & $0.0680$ & $0.747$ & $6.79$ & $0.174$ & $0.0840$ & $4.11$ & $5.66$ & $-1.40$ & $0.260$\\
$12.7$ & $0.136$ & $125$ & $0.0793$ & $0.813$ & $7.06$ & $0.194$ & $0.113$ & $4.57$ & $6.06$ & $-3.31$ & $0.318$\\
$12.9$ & $0.0179$ & $102$ & $0.0805$ & $0.914$ & $8.94$ & $0.121$ & $0.150$ & $5.89$ & $7.30$ & $-1.63$ & $0.297$\\
$13.1$ & $0.0277$ & $96.1$ & $0.0478$ & $0.881$ & $7.29$ & $0.184$ & $0.0762$ & $3.71$ & $5.38$ & $-2.42$ & $0.307$\\
$13.2$ & $0.225$ & $110$ & $0.0374$ & $0.786$ & $6.32$ & $0.129$ & $0.0508$ & $3.58$ & $5.24$ & $-3.33$ & $0.338$\\
$13.4$ & $0.00815$ & $93.8$ & $0.0333$ & $0.828$ & $7.97$ & $0.119$ & $0.0551$ & $3.65$ & $4.88$ & $-1.46$ & $0.247$\\
$13.7$ & $0.0240$ & $115$ & $0.0538$ & $0.926$ & $8.58$ & $0.164$ & $0.171$ & $4.91$ & $6.27$ & $-2.16$ & $0.319$\\
$13.9$ & $0.00998$ & $111$ & $0.0849$ & $0.730$ & $8.71$ & $0.188$ & $0.0849$ & $4.88$ & $5.85$ & $-1.42$ & $0.260$\\
$14.0$ & $0.145$ & $118$ & $0.0546$ & $0.716$ & $6.56$ & $0.161$ & $0.0541$ & $3.96$ & $5.19$ & $-2.23$ & $0.301$\\
$14.2$ & $0.00333$ & $94.8$ & $0.0696$ & $0.944$ & $6.89$ & $0.133$ & $0.143$ & $5.95$ & $7.42$ & $-1.30$ & $0.243$\\
$14.4$ & $0.164$ & $134$ & $0.0874$ & $0.779$ & $8.45$ & $0.176$ & $0.133$ & $5.44$ & $7.00$ & $-2.74$ & $0.335$\\
$14.5$ & $0.0505$ & $126$ & $0.0556$ & $0.815$ & $7.58$ & $0.104$ & $0.0967$ & $3.95$ & $5.42$ & $-1.77$ & $0.286$\\
$14.8$ & $0.00387$ & $108$ & $0.0656$ & $0.863$ & $7.49$ & $0.149$ & $0.0876$ & $4.57$ & $6.89$ & $-1.12$ & $0.224$\\
$15.0$ & $0.0324$ & $121$ & $0.0431$ & $0.756$ & $7.71$ & $0.145$ & $0.0638$ & $4.10$ & $5.39$ & $-1.71$ & $0.274$\\
\end{tabular}
\end{ruledtabular}
\endgroup
\end{table*}

\clearpage

%%%%%%%%%%%%%%%%%%%%%%%%%%%%%%%%%%%%%%%%%%%%%%%%%%%%%%%%%%%%%%%%%%%%%%%
\bibliographystyle{apsrev4-2}
\bibliography{ms}

\end{document}